\documentclass{article}
\usepackage{amsmath}
\usepackage{subcaption}
\usepackage{graphicx} 
\usepackage{hyperref, amssymb, amsmath}
\usepackage[capitalise]{cleveref}
\usepackage{xcolor}
\usepackage[]{geometry}
\usepackage{float} 
\usepackage[most]{tcolorbox} 

\usepackage{caption}

\usepackage[backend=biber, style=vancouver, isbn=false, url=false, doi=true, eprint=true]{biblatex}

\DeclareNameAlias{sortname}{family-given}
\graphicspath{{figures/}}

\newcommand{\dif}{\ensuremath{\operatorname{d}\!}}

\newcommand{\N}{\ensuremath{\mathbb{N}}}

\title{An optimisation principle predicts the evolution of fire resistance in a phenotype-structured model of savanna trees under recurrent fires}
\author{Amelie Sims$^1$, Lukas Eigentler$^{1,2}$, Mrinal Kanti Pal$^3$
	\\
	$^1${\footnotesize Warwick Mathematics Institute, University of Warwick, Coventry CV4 7AL, United Kingdom}\\
	$^2${\footnotesize Zeeman Institute for Systems Biology and Infectious Disease Epidemiology Research,} \\{\footnotesize University of Warwick, Coventry CV4 7AL, United Kingdom}\\
	$^3${\footnotesize University of Bristol Mumbai Enterprise Campus, Cignus Building, Powai, Mumbai, Maharashtra 400087, India}
}
\date{\today}

\newcommand{\rlin}{r_{\operatorname{\ell}}}
\newcommand{\nulin}{\nu_{\operatorname{\ell}}}
\newcommand{\rsigma}{r_{\operatorname{\sigma}}}
\newcommand{\nusigma}{\nu_{\operatorname{\sigma}}}
\newcommand{\tmax}{t_{\max}}
\newcommand{\alphamax}{\alpha_{\max}}

\begin{document}
	\maketitle
	
	\begin{abstract}
		Savannas are among the most frequently burnt ecosystems on Earth, and many savanna trees have adapted to recurrent fires by investing in fire resistance, such as thick bark, at the cost of reduced growth. Moreover, savanna fires are fuelled by grasses, which compete with trees. How the fire regime, the growth costs of fire resistance and tree–grass competition jointly shape its evolution, however, remains unclear. Here, we develop a phenotype-structured model of trees and grasses in which a heritable fire-resistance trait increases the fraction of tree biomass surviving a fire but reduces growth rate and carrying capacity. Using numerical simulations and formal analysis, we show that fire resistance evolves if the fire frequency exceeds a threshold set by the ratio of the marginal growth cost of fire resistance to its marginal relative benefit for fire survival, although it can also evolve below this threshold under sigmoidal trade-offs. The most common trait value at steady state maximises a fitness function that depends on the fire regime only through the long-term fire frequency, not on the timing of individual fires. This optimisation principle extends to randomly timed fires and to fires whose frequency increases with grass biomass and thus emerges from the eco-evolutionary dynamics. If fires occur independently of the vegetation, evolution consequently maximises time-averaged tree biomass rather than fire resistance, such that lower evolved fire resistance need not imply lower tree biomass. Close to the threshold, changes in the cost or efficiency of fire resistance that increase tree biomass can also increase grass biomass, despite tree–grass competition, provided that fires are sufficiently infrequent. A tree population's level of fire resistance is therefore, on its own, an imperfect indicator of its ability to maintain biomass under recurrent fires.
	\end{abstract}	

    \paragraph{Author summary:}
    Savannas, where scattered trees grow among grasses, burn more often than almost any other ecosystem, and without fire many would probably become closed forests. Many savanna trees protect themselves with thick bark, but resources invested in bark cannot be used for growth. Moreover, the grasses that fuel these fires compete with trees. We developed a mathematical model to understand how much fire resistance evolves under these conditions. Trees in our model differ in how well they survive fires and how fast they grow, and evolve through mutation and natural selection. We found that evolution follows a simple rule that weighs the cost of fire resistance against its benefit and depends only on the average frequency of fires, not on their exact timing. Evolution therefore does not simply favour the most fire-resistant trees, and less resistant populations can maintain more biomass than more resistant ones. Surprisingly, cheaper or more effective fire protection can, under some conditions, also benefit the grasses that compete with trees. Predicting how savanna trees cope with changing fire regimes may therefore benefit from knowing not only how fire-resistant they are, but also how costly and effective this protection is.
	

	
		


	\section{Introduction}

	Savannas, characterised by a continuous layer of grasses and a discontinuous layer of trees, are among the most extensive biomes on Earth, with tropical savannas alone covering approximately one eighth of the global land surface \parencite{Scholes1997}, and they are among the most frequently burnt ecosystems in the world \parencite{Bond2005}. Simulations of global vegetation in the absence of fire suggest that the area covered by closed forests would approximately double, mostly at the expense of C$_4$ grasslands and savannas \parencite{Bond2005}, highlighting that recurrent fires are a key determinant of tree cover (or rather, lack thereof) in savannas. Savanna trees possess a range of traits that enable them to persist under recurrent fires, and fire is widely regarded as a major selective pressure on such traits \parencite{Keeley2011}. Prominent among these traits is thick bark, which insulates the vascular cambium (the layer of dividing cells that produces new wood and inner bark) from the heat of a fire and thereby enables stems to survive fires \parencite{Gignoux1997,Hoffmann2003,Lawes2013}. Phylogenetic evidence from the Brazilian Cerrado suggests that fire-adaptive traits evolved repeatedly in different plant lineages \parencite{Simon2009}, and investment in thick bark has been identified as a pervasive adaptation to frequent fires in savannas and forests worldwide \parencite{Pausas2015,Pellegrini2017}. Fire resistance, however, comes at a cost. Resources allocated to bark are not available for stem and height growth, leading to lower growth rates and lower carrying capacities in populations with evolved fire resistance \parencite{Lawes2011,Lawes2013,Hoffmann2012,Rossatto2009,Scalon2020}. Fire protection typically increases nonlinearly with bark thickness \parencite{Lawes2011,Lawes2013,Hoffmann2012,Pausas2015}. 

	The fire regime is, in turn, shaped by the vegetation. Grasses provide the fine fuel that carries fires and, although fires typically consume their above-ground biomass, perennial grasses regrow from below-ground buds after burning \parencite{Hiers2021}. Trees, by contrast, commonly suppress grass growth through competition for light, water and nutrients \parencite{Scholes1997}. Once tree canopies are sufficiently closed to exclude grasses, fires are suppressed \parencite{Hoffmann2012}. The feedback between fire and vegetation is commonly seen as the cause of bistability of savanna and forest as steady states under similar climatic conditions \parencite{Staver2011,Hirota2011}, although the generality of this interpretation is debated \parencite{Higgins2024}. Consequently, the traits of savanna trees influence not only how trees respond to fire, but, through competition with grasses, also the availability of fuel and hence the fire regime itself.

	Mathematical models have provided substantial insight into the dynamics of such tree--grass--fire systems (see \cite{Sankaran2004,Holdo2023,Yatat2018a,Sterl2026} for reviews). Spatio-temporal models, for example, have shown that fires can greatly slow down or even halt the invasion of grassland by forest \parencite{Yatat2018b,Wuyts2023}, and that the spatial spread of fire and vegetation affects the stability of forest and savanna and the location and shape of the boundaries between them \parencite{Schertzer2015,Hebert-Dufresne2018,Wuyts2019,Goel2020}. Other models neglect spatial structure and focus on the temporal dynamics of tree and grass biomass. In many of these models, the impact of fire is represented by a continuous loss of biomass or by a mortality rate that depends on grass biomass \parencite{vanLangevelde2003,Accatino2010,Staver2012}. Others represent fires as discrete events that occur either stochastically \parencite{Higgins2000,DOdorico2006,Baudena2010} or periodically, the latter using impulsive differential equations \parencite{TchuinteTamen2016,Yatat2017,Hoyer-Leitzel2021}. Several models additionally account for the dependence of the fire frequency on the vegetation \parencite{Klimasara2023,Klimasara2018}, which, combined with stochastic fire occurrences, results in piecewise-deterministic Markov processes, i.e. stochastic processes that combine deterministic dynamics between fires with randomly timed jumps \parencite{Davis1984}. 
	
	Beyond developing an understanding of grass-tree interactions in fire-prone ecosystems across ecological timescale, recent work has started to investigate the eco-evolutionary dynamics between vegetation-fire feedbacks and tree fire resistance. For example, \textcite{Magnani2023} developed a minimal model of plant communities composed of plant functional types that differ in their competitive ability, flammability and response to fire. Assuming stochastic fires whose frequency depends on the flammability of the community, they showed that the fire response of the strongest competitor determines whether alternative community states exist. This approach has recently been extended to communities of many species \parencite{Torrassa2025}. Nevertheless, these models commonly treat plant traits as fixed parameters of a small number of predefined species or plant functional types. Notable exceptions exist. For example, \textcite{Randhawa2025} incorporated variation in sapling fire resistance and in demographic traits of savanna trees into a mean-field savanna model and showed that such trait variation can reduce the extent of bistability. Moreover, \textcite{Trugman2018} included investment in bark and its associated growth cost in the highly detailed Ecosystem Demography model \parencite{Longo2019} to show that fire resistance increases the size of parameter space leading to savanna states. Finally, in trait-flexible individual-based models, trait combinations emerge through inheritance, mutation and selection among individual plants, and simulations of such models suggest that fire selects for traits that enhance fire protection \parencite{Scheiter2013}. However, the former studies consider fixed sets of trait values that cannot change through mutation, and the complexity of the latter makes it difficult to identify general principles that govern how the fire regime shapes the evolution of fire resistance.

	Theoretical studies of the evolution of fire-related traits have predominantly focussed on flammability \parencite{Bond1995,Kerr1999,Schwilk2002,Schertzer2018,Uyehara2018} and on post-fire regeneration strategies. The latter include the allocation of resources to below-ground storage for resprouting \parencite{Iwasa1997} and serotiny, i.e.\ the retention of seeds in closed cones or fruits until their release is triggered by fire \parencite{Enright1998,Tonnabel2012,Vincenzi2014}. Theoretical studies of investment in fire resistance itself have, to our knowledge, mostly considered the optimal allocation of resources to bark in individual trees \parencite{Jackson1999,Hoffmann2025}. Such individual-level approaches, however, neglect competition between trees with different fire-resistance strategies, competition between trees and grasses, and the feedback between vegetation and fire. Consequently, it remains unclear (i) under which conditions fire resistance evolves in savanna trees, (ii) whether the evolved level of fire resistance can be predicted from its costs and benefits and the fire regime, and how this depends on the shape of the trade-off between fire resistance and growth, (iii) how the evolution of fire resistance affects the biomass of trees and of grasses, the main fuel of savanna fires, and (iv) to what extent these outcomes depend on the timing of fires and on feedbacks between vegetation and fire.

	Addressing these questions requires a modelling framework in which the distribution of fire resistance within a tree population changes through selection and mutation, while accounting for competition between trees and grasses and for recurrent fires. Frameworks to model the evolution of continuous traits include quantitative genetics \parencite{Lande1976}, adaptive dynamics \parencite{Metz1992,Geritz1998}, individual-based models \parencite{DeAngelis2005} and phenotype-structured population models \parencite{Diekmann2005}, several of which can be derived as different limits of the same stochastic individual-based description \parencite{Champagnat2006}. Phenotype-structured models describe the dynamics of the density of a population across a continuous trait space, with mutations of small effect commonly represented by a diffusion term in trait space \parencite{FigueroaIglesias2018}. In contrast to adaptive dynamics, which typically considers a monomorphic resident population and asks whether rare mutants with similar trait values can invade it \parencite{Geritz1998}, phenotype-structured models track the entire trait distribution and thereby allow selection and mutation to act simultaneously, capturing both standing trait variation and transient evolutionary dynamics. Similarly, in contrast to quantitative genetics, which commonly assumes that the trait distribution retains a fixed shape, typically a normal distribution with constant variance, and thereby reduces the evolutionary dynamics to those of the mean trait \parencite{Lande1976,Abrams2001}, phenotype-structured models impose no a priori assumptions on the shape of the trait distribution, which can, for example, become skewed or multimodal, or accumulate at the boundary of the trait space. 
	Moreover, the long-term outcome of phenotype-structured models can commonly be characterised analytically in the limit of small mutations. In periodically fluctuating environments, for example, the trait distribution then concentrates around the trait that maximises the time-averaged per-capita growth rate \parencite{Mirrahimi2015,FigueroaIglesias2018}, a quantity closely related to the invasion fitness of adaptive dynamics \parencite{Metz1992}. Numerical simulations of the full trait distribution can thereby be complemented by analytical predictions.

	In this paper, we develop and analyse a phenotype-structured model of the eco-evolutionary dynamics of savanna trees and grasses under recurrent fires. Trees are structured by a continuous fire-resistance trait that increases the fraction of tree biomass that survives a fire, at the cost of a reduced growth rate and carrying capacity, and evolution of this trait is modelled by diffusion in trait space. Fires are modelled as instantaneous events that destroy all above-ground grass biomass and a trait-dependent fraction of tree biomass. We consider fires that occur periodically, as a homogeneous Poisson process, and as an inhomogeneous Poisson process whose rate increases with grass biomass, which results in a piecewise-deterministic Markov process, and we compare linear and sigmoidal functional responses of the tree growth rate and fire survival to the fire-resistance trait. Firstly, we show that evolution of fire resistance can be predicted by the ratio of the marginal growth cost of fire resistance to its marginal relative benefit for fire survival. Secondly, we show that the modal trait (the most common trait value) at steady state maximises a fitness function that depends on the long-term fire frequency only, and not on the precise timing of individual fires. Thirdly, we show that, as a consequence, evolution maximises the time-averaged total tree biomass rather than fire resistance itself, such that lower evolved fire resistance need not imply lower tree biomass. Fourthly, we show that, close to the threshold for the evolution of fire resistance, changes in the cost or efficiency of fire resistance that increase tree biomass can simultaneously increase grass biomass, despite tree--grass competition, provided that fires are sufficiently infrequent. Finally, we show that these predictions extend to stochastic fire regimes and to vegetation-dependent fire regimes, in the latter of which the fire frequency is an emergent property of the eco-evolutionary dynamics. We further discuss how our evolutionary results may be interpreted from a community assembly perspective and highlight model limitations.

	\section{Methods}
	
	\subsection{Model}

	\textbf{Between-fire dynamics}\\
	We denote by $G(t)$ the grass density at time $t\ge 0$ and by $T(t, \alpha)$ the density of trees with fire resistance trait value $\alpha \in [0,\alphamax]$ at time $t$. The lower bound $\alpha=0$ represents a state of minimal fire resistance, the upper bound $\alpha=\alphamax$ a state of maximal achievable fire resistance. Trade-offs between fire resistance and growth rate will naturally lead to the existence of upper bounds (see below). Between fires, grasses are assumed to grow logistically with maximum growth rate $r_G$ and carrying capacity $K_G$ in the absence of trees. Trees without fire resistance ($\alpha=0$) are also assumed to grow logistically with maximum growth rate $r_T(0)$ and carrying capacity $K_T$, independent of the presence of grasses, reflecting the asymmetry of tree--grass competition \parencite{Scholes1997,Beckage2011,TchuinteTamen2016,Hoyer-Leitzel2021}. Fire resistance is assumed to reduce both the tree maximum growth rate and the tree carrying capacity \parencite{Gignoux1997,Rossatto2009,Hoffmann2012,Trugman2018}; the maximum growth rate of phenotype $\alpha$ is a decreasing function $r_T(\alpha)$ and its carrying capacity is $\frac{r_T(\alpha)}{r_T(0)}K_T$, which ensures that selection acts on the trait even when the tree population is at carrying capacity. The functional forms of $r_T(\alpha)$ are discussed below. The presence of trees is assumed to reduce the grass carrying capacity \parencite{Scholes1997,Accatino2010,Beckage2011,Klimasara2018}, with the reduction being proportional to the total tree density 
	\begin{align*}
		\overline{T}(t) = \int_0^{\alphamax} T(t, \alpha) \dif \alpha.
	\end{align*}
	We defined the tree-mediated grass carrying capacity to be 
	\begin{align*}
	 K_G(1-p)\left(1-\frac{\overline{T}}{K_T}\right)+pK_G, \quad 0<p<1.
	 \end{align*}
	This is a decreasing function with total tree density with maximum $K_G$ (if $\overline{T}=0$) and minimum $pK_G$ (if $\overline{T}=K_T$). Evolution of fire resistance in trees was modelled by diffusion with diffusion coefficient $\varepsilon>0$. This assumes that mutations occur at a constant rate, independent of the trait value, and that the impact of a single mutation is small. Such a ``trait diffusion'' is commonly used in eco-evolutionary models \parencite{Champagnat2006,Perthame2010,Mirrahimi2015,Eigentler2025} and related settings, such as phenotypically structured models of cancer growth \parencite{Ardaseva2020}. Although we primarily interpret the model in evolutionary terms, it can alternatively be read as a model of community assembly along a fire-resistance axis, in which $T(t,\alpha)$ describes the biomass of many tree species ordered by their fire resistance and diffusion represents the input of new trait values, for example through immigration, rather than mutation (see \Cref{sec: community assembly}). To prevent mutations causing trait values outside the finite interval, we assumed no-flux boundary conditions \parencite{Ardaseva2020,Eigentler2025}.

	Combined, the dynamics of the grass and tree populations between fires result in a hybrid system of an ordinary differential equation (ODE) and a partial differential equation (PDEs), which reads
	\begin{align}\label{eq: between fire eq}
		\begin{split}
		\frac{\dif G}{\dif t} &= r_G G \left(1 - \frac{G}{K_G(1-p)\left(1-\frac{\overline{T}}{K_T}\right)+pK_G}\right),\\
		\frac{\partial T}{\partial t} &= 
		r_T(\alpha) T \left(1 - \frac{\overline{T}}{\frac{r_T(\alpha)}{r_T(0)}K_T}\right) 
		+ \varepsilon \frac{\partial^2 T}{\partial \alpha^2}.
		\end{split}
	\end{align}

	\textbf{Fire events}\\
	Fires were assumed to instantaneously reduce both tree and grass biomass \parencite{Baudena2010,TchuinteTamen2016,Hoyer-Leitzel2021}. Each fire was assumed to destroy all above-ground grass biomass, with only a fraction $0<F_G<1$ of total biomass remaining below ground, representing root networks and bud banks \parencite{TchuinteTamen2016,Hiers2021}. Trees were assumed to be affected by fire in a trait-dependent manner, with the fraction of biomass remaining after a fire being an increasing function $0<F_T(\alpha)<1$ of the fire resistance trait $\alpha$ \parencite{Gignoux1997,Hoffmann2012,Trugman2018,Hoffmann2025}. The functional forms of $F_T(\alpha)$ are discussed below.

\begin{figure}
		\includegraphics[width=\linewidth]{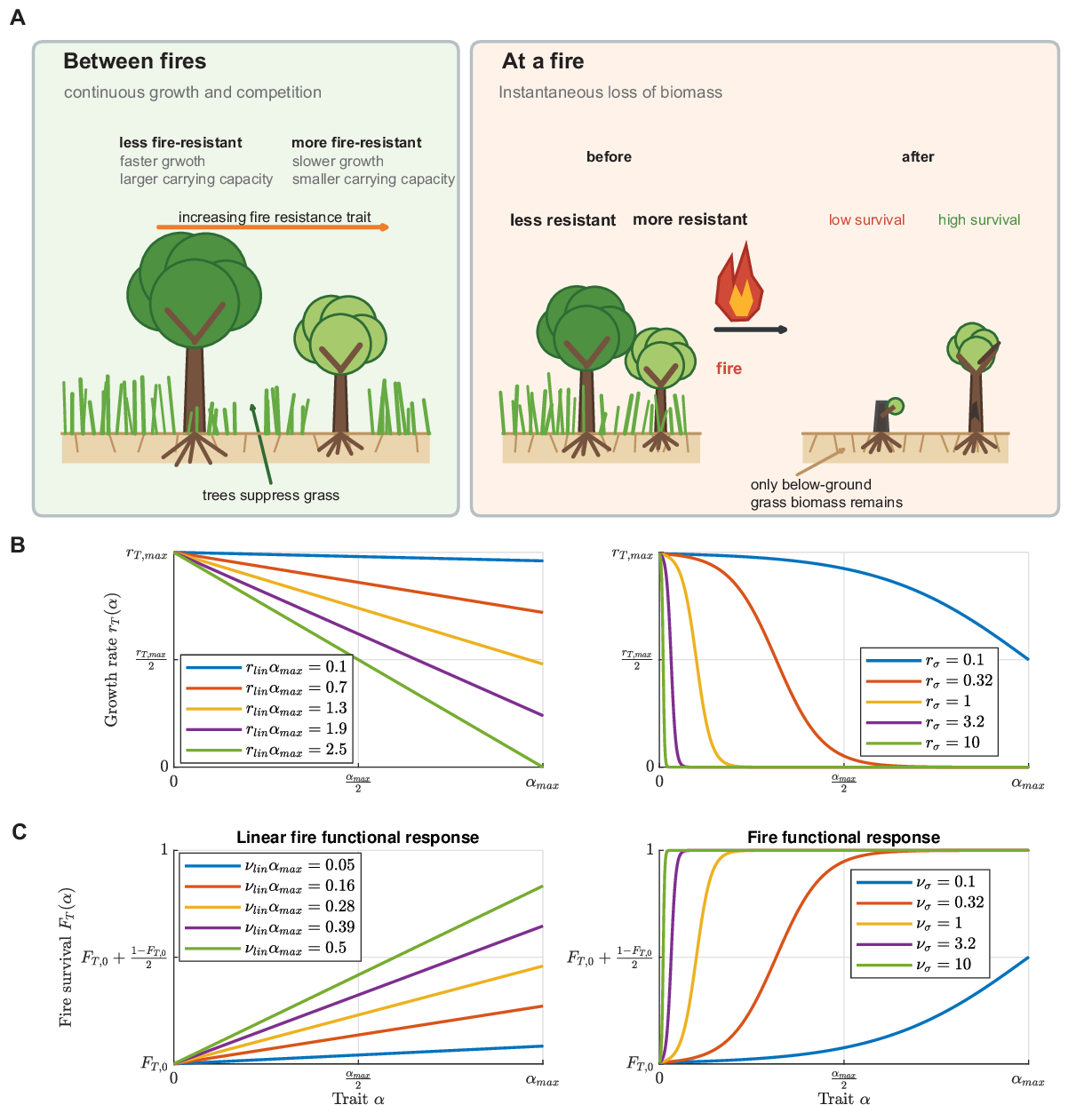}
		\caption{\textbf{The model. A:} Model schematic. \textbf{B:} Growth rate functional responses. \textbf{C:} Fire survival functional responses. }\label{fig: model}
	\end{figure}

	We used a number of different approaches to model the timings of fires. In the simplest case, fires were assumed to occur periodically with period $\tau>0$ \parencite{TchuinteTamen2016,Yatat2017,Hoyer-Leitzel2021}. To explore the impact of randomness in fire arrival times, we also considered fires as a Poisson process with rate such that the mean interarrival time is $\tau$ \parencite{Baudena2010}. Finally, we assumed that fire occurrences were driven by the grass population (representing its flammability) instead of a density-independent process. For this, we assumed an inhomogeneous Poisson process with rate
	\begin{align*}
		\lambda(G(t)) = Q_F(1-F_G) G(t),	
	\end{align*}
	where $Q_F>0$ quantifies the flammability of grass. Note the dependence on the proportion of above-ground grass biomass ($1-F_G$); below ground biomass is assumed to not fuel the fire. Combined, the between fire dynamics \eqref{eq: between fire eq} and the inhomogneenous Poisson process for fire occurrences result in a piecewise-deterministic Markov process (PDMP) \parencite{Davis1984}, as in earlier models of savanna dynamics with random fires \parencite{Baudena2010,Klimasara2018,Klimasara2023}. For a schematic of the model, see \Cref{fig: model}A.

	For the functional responses of the tree growth rate and fire resistance, we considered linear functions
	\begin{align}\label{eq: linear functional response}
		\begin{split}
		r_T(\alpha) &= \max\{r_{T,\max} - \rlin \alpha, 0\}, \quad \rlin > 0, r_{T,\max}>0\\
		F_T(\alpha) &= \min\{F_{T,\min} + \nulin \alpha, 1\}, \quad \nulin > 0, 0<F_{T,\min}<1
		\end{split}
	\end{align}
	as well as sigmoidal functional responses
	\begin{align}\label{eq: sigmoidal functional response}
		\begin{split}
		r_T(\alpha) &= \frac{r_{T,\max}}{1 + e^{\rsigma\alpha - \frac{\alphamax}{10}}}, \quad \rsigma>0, r_{T,\max}>0\\
		F_T(\alpha) &= F_{T,\min} + \frac{1-F_{T,\min}}{1 + e^{\frac{\alphamax}{10}- \nusigma\alpha}}, \quad \nusigma>0, 0<F_{T,\min}<1.
		\end{split}
	\end{align}
	The linear functional responses are a modelling choice that serves as the simplest reference case, whereas the sigmoidal functional responses capture the threshold-like dependence of fire survival on bark thickness observed empirically \parencite{Lawes2011,Hoffmann2012}. Visualisations of these functional responses are shown in \Cref{fig: model}B-C. In practice, we chose parameters for the linear responses such that the truncations in \cref{eq: linear functional response} are never active, i.e.\ $\rlin \alphamax \le r_{T,\max}$ and $\nulin \alphamax < 1-F_{T,\min}$.

	A bounded trait space is necessary for numerical simulations, but, since the trait is phenomenological, the numerical value of $\alphamax$ has no direct biological interpretation. Instead, it sets the scale relative to which the cost and efficiency of fire resistance and the effect of mutations are measured. For linear functional responses, for example, changing $\alphamax$ at fixed $\rlin\alphamax$ and $\nulin\alphamax$ is equivalent to rescaling the diffusion coefficient $\varepsilon$ by $\alphamax^{-2}$. Moreover, even in an unbounded trait space, the trade-off between fire resistance and growth would limit the level of fire resistance that is advantageous, because fire survival cannot exceed one, whereas further investment continues to reduce growth. The upper bound is therefore only expected to constrain the evolutionary dynamics if fire resistance is sufficiently cheap and efficient, and fires sufficiently frequent, for selection to favour investments beyond $\alphamax$, in which case the trait distribution would accumulate at the upper bound.

	\textbf{Parameter values}\\
	Given that the mathematical model is phenomenological and does not aim to describe dynamics of specific species, we estimated parameters qualitatively instead of quantitatively. As a consequence, all our results are qualitative; calibrating the model to specific ecosystem is left for further work. 
	For the maximum growth rates, we assumed an order of magnitude difference ($r_G \gg r_T(\alpha)$) to represent grasses faster growth \parencite{Accatino2010}. By contrast, we assumed that grasses had a lower baseline carrying capacity than trees ($K_G<K_T$) \parencite{TchuinteTamen2016,Yatat2017}, mainly motivated by trees' larger mass per unit area. Since mutations were assumed to occur on a much longer timescale than the ecological dynamics, the diffusion parameter was assumed to be small ($\varepsilon \ll 1$) \parencite{Champagnat2006,Perthame2010,Mirrahimi2015}. Unless otherwise stated, we used the following parameter values: $r_G = 20$, $K_G = 12$, $p = 0.045$, $K_T = 60$, $\varepsilon = 0.01$, $r_{T,\max} = 2.5$, $\rlin = 0.25/\alphamax$, $\rsigma= 0.1$, $\nulin = 0.5/\alphamax$, $\nusigma = 0.1$, $F_{T,\min} = 0.4$, $\tau =3$, $F_G=0.045$, $Q_F = 0.232$ and $\alphamax=50$.

	\subsection{Analysis methods}
	For the periodic and homogeneous Poisson fire regimes, we predefined fire interarrival times as the set $\{t_1, \dots, t_n\}$, where $t_i=\tau$ in the periodic case and the $t_i$ are independent and exponentially distributed with mean $\tau$ in the homogeneous Poisson scheme, and where $n$ is sufficiently large such that $\sum_i^n t_i > \tmax$. For the $k$-th inter-fire interval $[\sum_{i<k}t_i, \sum_{i\le k}t_i]$, we simulated the between-fire equations \eqref{eq: between fire eq}, by discretising the trait space $[0,\alphamax]$ into $N\in \N$ (here $N=201$) equidistant points $\{0,\alpha_2, \dots, \alpha_{N-1}, \alphamax\}$, approximating the diffusion term using a central finite differences approximation and solving the resulting system of $N+1$ ODEs using Matlab's ode solver ode15s. Following simulation of the $k$-th inter-fire period, the densities were updated using the fire dynamics described above. These updated densities formed the initial condition for the simulation of the $k+1$-th inter-fire interval. For the first inter-fire interval, we constructed an initial condition by simulating the between-fire system without fire applications until a steady state was reached. We numerically defined a steady state to be a solution for which over an interval of 10 time units, absolute (resp. relative) changes in all densities (grass, and discretised tree phenotypes) were smaller than $10^{-8}$ (resp. $10^{-6}$). The initial condition for this first run was chosen as $G(0) = 0.1K_G$, with $T(\alpha_i,0)$ at each grid point $\alpha_i$ drawn independently from a uniform distribution on $[0,0.2K_T/\alphamax]$, such that the expected total tree biomass was $0.1K_T$, to represent a state of low biomass with a tree population spread across the whole trait space. Poisson fire regimes were run for a fixed number of time units ($t=10{,}000$), and the first 1,000 time units were discarded as transient before computing time averages. Simulations of periodic fire regimes were run to steady state. For this, we calculated the one-period biomass differences
	\begin{align*}
		\Delta_\tau G(t) = |G(t) - G(t-\tau)|, \quad \Delta_\tau T(t,\alpha) = |T(t,\alpha) - T(t-\tau, \alpha)|, \quad t>\tau,
	\end{align*}
	and terminated simulations once the maximum one-period difference remained below a threshold for three consecutive periods. Thresholds used the same values as for constant steady states.

	The PDMP is simulated using the integrated hazard method (see e.g., \cite{Cocozza-Thivent2021}). Starting from the most recent fire at time $t=t_n$ (or $t=0$ for the first fire), we draw a random number $E \sim \operatorname{Exp}(1)$. We then define the integrated hazard as
	\begin{align*}
	H(t) = \int_{t_n}^t \lambda(G(s)) \dif s,
	\end{align*} 
	and simulate the between-fire dynamics \eqref{eq: between fire eq} until time $t=t^*$ such that $H(t^*) = E$. Then, the next fire occurs at $t_{n+1} = t^*$ and the impact of fire is applied as described above. PDMP simulations were run for 100,000 time units, and the first 1,000 time units were discarded as transient before computing time averages. Note the longer runtimes compared with the homogeneous Poisson case. These were chosen because the reported solution metrics converged much slower in the PDMP case.

	\section{Results and discussion}
	
	\subsection{Long-term absence of fires leads to evolution towards no fire resistance}

\begin{figure}
		\centering
		\includegraphics[width = \linewidth]{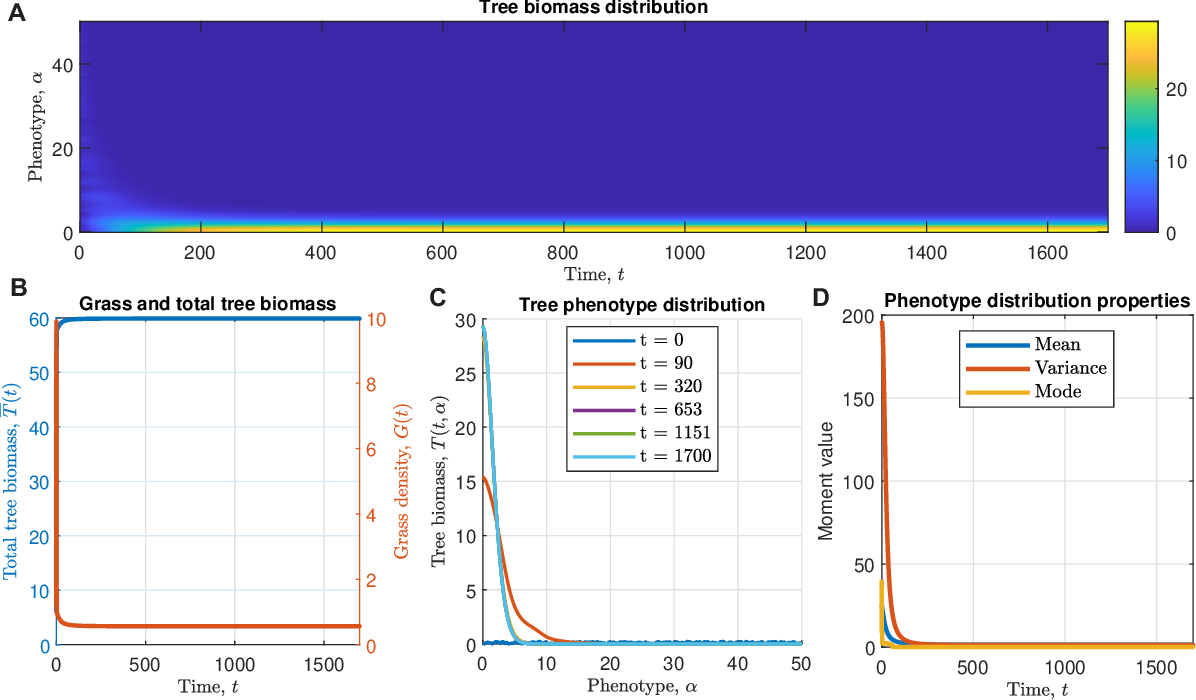}
		\caption{\textbf{Model dynamics in the absence of fire.} \textbf{A:} Heat map showing tree biomass over time and trait space for $\rlin\alphamax = 0.2$. \textbf{B:} Grass and total tree biomass over time. Note the different axis limits. \textbf{C:} Snapshots of tree phenotype distribution at selected time points. \textbf{D:} Tree phenotype distribution properties over time. This simulation used a linear functional response. For a similar result with sigmoidal responses, see \Cref{fig: no fire sigmoidal}.}\label{fig: no fire}
	\end{figure}

	We first established the behaviour of model solutions in the absence of fires for both linear (\Cref{fig: no fire}) and sigmoidal (\Cref{fig: no fire sigmoidal}) functional responses. As expected, this showed convergence of the grass and total tree biomass to a steady state (\Cref{fig: no fire}B), with tree evolution towards a state of no fire resistance, i.e. zero modal trait (\Cref{fig: no fire}C). Such states were characterised by a unimodal phenotype distribution with zero mode. Mean and variance were non-zero due to a mutation-selection balance (\Cref{fig: no fire}D). 
	
	A parameter sweep across the different linear and sigmoidal functional responses in the tree growth rate showed that the zero-mode of the steady state tree phenotype distribution was independent of the cost of fire resistance (\Cref{fig: 1d bifurcation no fire}). The parameter sweep further showed that the mean and variance of the tree phenotype distribution at steady state, as well as the time required to reach steady state increased with decreasing fire resistance cost (\Cref{fig: 1d bifurcation no fire}).

	\subsection{Low cost leads to evolution of fire resistance}
	We next investigated how periodic fire occurrences affect the eco-evolutionary dynamics. For this, we performed a 2-dimensional bifurcation analysis across the parameters defining the cost of fire resistance ($\rlin$ and $\rsigma$ for linear and sigmoidal responses, respectively) and efficiency of fire resistance ($\nulin$ and $\nusigma$ for linear and sigmoidal responses, respectively). The parameter sweep showed that reductions in the cost of fire resistance increased the modal tree trait at steady state, unless it remained zero or was already at the upper bound $\alphamax$ (\Cref{fig: periodic fires main}A,B). Interestingly, the response of the modal trait to changes in the efficiency of fire resistance differed between functional responses. For linear functional responses, the modal trait was increasing with fire resistance efficiency (\Cref{fig: periodic fires main}A). For sigmoidal functional responses, the dependence was more nuanced. The highest modal traits occurred for intermediate efficiencies. Higher efficiencies led to a larger region of parameter space with non-zero modal traits, but with lower modal traits than those caused by intermediate efficiencies (\Cref{fig: periodic fires main}B). The concentration of the highest modal traits at intermediate efficiencies is a natural consequence of the sigmoidal functional response. Higher fire resistance efficiencies lead to near maximum survival ($F_T(\alpha) \approx 1$) for smaller trait values than at lower fire resistance efficiencies. If, simultaneously, fire resistance is cheap, i.e., only leads to near zero growth ($r_T(\alpha) \approx 0$) for larger trait values, then increases in the trait value would lead to little benefit despite increased cost (\Cref{fig: model}B-C).


	\subsection{Selection of modal tree traits follows an optimisation principle depending on the number of fires only}\label{sec: optimisation principle}
	We next sought to explain the selection of the modal tree trait more formally. We found that the modal tree trait selected at steady state under both functional responses maximised the fitness function
	\begin{align}\label{eq: optimisation principle}
		\Phi(\alpha) = r_T(\alpha) + \lambda \ln\left(F_T(\alpha)\right),
	\end{align}
	where $\lambda = \frac{1}{\tau}$ denotes the fire frequency (\Cref{sec: appendix optimisation principle}). Computing the predicted modal traits showed excellent agreement with the observed modal trait (\Cref{fig: periodic fires main}C-D).

	The fitness function $\Phi$ has an intuitive interpretation: it is the long-term per-capita growth rate of phenotype $\alpha$ in the absence of competition, comprising growth between fires, $r_T(\alpha)$, and the average logarithmic loss of biomass due to fire per unit time, $\lambda\ln(F_T(\alpha))$. Competition does not enter $\Phi$, because our assumption that carrying capacity is proportional to the maximum growth rate implies that all phenotypes experience the same per-capita reduction in growth due to competition, $r_T(0)\overline{T}(t)/K_T$. This not only highlighted how any trade-offs between fire resistance cost and efficiency affect the modal trait, but also revealed the impact of the fire frequency on the evolutionary dynamics without the need for running a parameter sweep.

The maximisation principle also predicted that the modal trait evolves towards non-zero fire resistance if
\begin{align*}
	\Phi'(0)>0 \Longleftrightarrow \lambda>\lambda_c:=-\frac{r_T'(0)F_T(0)}{F_T'(0)},
\end{align*}
i.e.\ if the relative increase in fire survival gained by a small investment in fire resistance, multiplied by the fire frequency, exceeds the associated reduction in growth rate. This condition is sufficient, but not necessary, for the evolution of fire resistance as shown by the case of sigmoidal functional responses (\Cref{sec: appendix optimisation principle}).

	From a methodological perspective, the optimisation principle identified in this study is closely related to results for phenotype-structured population models, in which, in the limit of small mutations, the trait distribution concentrates at evolutionary steady states. Such evolutionary steady states correspond to local maxima of the per-capita growth rate in the environment set by the population itself \parencite{Diekmann2005}. Similarly, in time-periodic environments, \textcite{Mirrahimi2015} and \textcite{FigueroaIglesias2018} showed that the population concentrates around the maximiser of a time-averaged growth rate. In our model, the fitness function $\Phi$ is the analogue of such a time-averaged growth rate: each fire reduces the density of phenotype $\alpha$ by $\ln(F_T(\alpha))<0$, and $\lambda\ln(F_T(\alpha))$ is the time average of these changes. As a consequence, $\Phi(\alpha)-\Phi(\alpha_r)$ is the invasion fitness, i.e., the long-term per-capita growth rate, of a rare phenotype $\alpha$ in a resident population concentrated at resident phenotype $\alpha_r$ \parencite{Metz1992}. This links the phenotype-structured description of our model to adaptive dynamics. Our results extend this characterisation in two respects. Firstly, since only the long-term number of fires enters $\Phi$, the characterisation does not require periodicity and also applies to stochastic fire regimes (see also \Cref{sec: random fire}). Secondly, under vegetation-dependent fire regimes, the fire frequency that enters $\Phi$ is an emergent property. We note, however, that our derivation of the optimisation principle was formal, as it neglected mutations, and that a rigorous treatment of the limit of small mutations for impulsive and stochastic environments, for example using the Hamilton--Jacobi approach employed by \textcite{Mirrahimi2015} and \textcite{FigueroaIglesias2018}, remains an open problem. 

	\subsection{Evolution maximises tree biomass rather than fire resistance}\label{sec: tree biomass}
\begin{figure}
		\includegraphics[width=\linewidth]{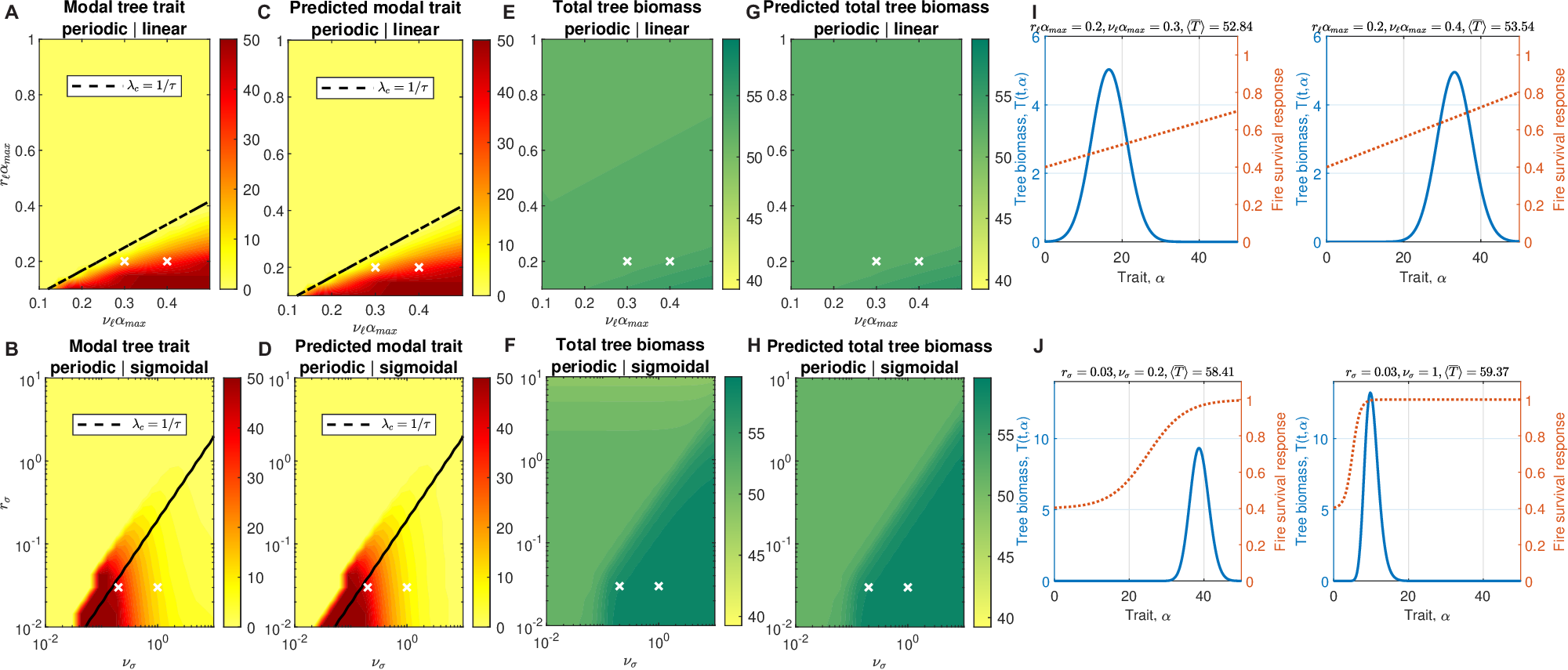}
		\caption{\textbf{Tree dynamics under periodic fire regimes. A,B}: Heat map showing the average (over time) modal tree trait at steady state under periodic fire regimes for linear (A) and sigmoidal (B) functional responses. The dashed line shows the location in parameter space where $\lambda_c=\frac{1}{\tau}$. \textbf{C,D}: Heat map showing the predicted modal tree trait. The prediction shows the trait value at which the function $\Phi(\alpha)$, defined in \cref{eq: optimisation principle}, attains its maximum. Dashed line as in A,B. \textbf{E,F}: Average (over time) total tree density for the same simulations as in A,B. \textbf{G,H}: Predicted total tree density, defined in \eqref{eq:mean_tree_biomass}. \textbf{I,J}: Example tree distributions at steady state (midway between fires) under different parameter values, superimposed onto the fire survival functional response. The white markers in A-H highlight the parameter values used in I and J.}\label{fig: periodic fires main}
	\end{figure}

	Having observed that the modal trait does not necessarily increase with increased fire resistance efficiency, we investigated the impact of functional responses on the total tree biomass at steady state in the periodic fire regime. This showed an increase of total tree biomass with decreasing cost and increasing fire resistance efficiency (\Cref{fig: periodic fires main}E-F). We analytically confirmed our observations for the simplified case of no mutations ($\varepsilon=0$) by finding that the total tree biomass was given by
	\begin{equation}
    	\langle \overline{T} \rangle(\lambda)  = \frac{K_T}{r_T(0)} \Phi(\alpha^\ast;\lambda),
    	\label{eq:mean_tree_biomass}
    \end{equation}
	where $\alpha^\ast$ was the maximiser of $\Phi$ for fixed fire frequency $\lambda$ (\Cref{fig: periodic fires main}G-H). 
	
	Combined with the results reported above, this highlights that lower trait values do not necessarily lead to lower tree biomass as for the sigmoidal responses, the parameter region of highest modal trait was not correlated with the region of highest total tree biomass. This can be understood as follows. For linear functional responses, under fixed fire resistance cost ($\rlin$), increases in the steepness of the fire resistance efficiency functional response ($\nulin$) make higher trait values more advantageous due to the increased benefit and same cost. Total biomass thus increases with the modal trait (\Cref{fig: periodic fires main}I). By contrast, under sigmoidal functional responses, for fixed fire resistance cost ($\rsigma$), increases in the fire resistance efficiency ($\nusigma$) cause the sigmoidal increase in the fire survival functional response to move to smaller trait values, as discussed in \Cref{sec: optimisation principle}. In these cases, the steady state distribution is concentrated around the smallest trait values that give near maximal fire protection. Further increases in the fire resistance efficiency thus shift the modal trait towards even smaller values, while simultaneously increasing total biomass as smaller trait values exhibit smaller costs (\Cref{fig: periodic fires main}J).

	The evolutionary maximisation of time-averaged total tree biomass is an instance of the pessimisation principle of evolutionary theory \parencite{Mylius1995,Metz2008}: if the environment affects the fitness of all phenotypes through a single quantity, and in the same monotonic manner, evolution leads to the phenotype that renders this environment as unfavourable as possible for all other phenotypes. In our model, this quantity is the total tree biomass, and the evolved phenotype is the one that sustains the highest time-averaged total tree biomass, thereby preventing the invasion of any other phenotype. This has two implications. Firstly, the level of fire resistance of a tree population is, on its own, an imperfect indicator of its ability to maintain biomass under recurrent fires. Trait-based assessments of the vulnerability of tree communities to changing fire regimes, for example based on bark thickness \parencite{Pellegrini2017}, may therefore benefit from accounting for the efficiency and the growth costs of a given investment in fire resistance. Secondly, optimisation principles of this type preclude evolutionary diversification \parencite{Metz2008}. 
	
	This contrasts with earlier results from models of vegetation--fire feedbacks. For example, \textcite{Torrassa2025}, building on the minimal model of \textcite{Magnani2023}, showed that, in simulated Mediterranean and boreal plant communities composed of many plant types with randomly pre-assigned traits, compositional and functional diversity typically peak at intermediate fire frequencies. This difference arises from the structure of competition. In the models of \textcite{Magnani2023} and \textcite{Torrassa2025}, competition is hierarchical, i.e., each plant type colonises empty space and space occupied by weaker competitors, which allows multiple plant types to coexist as in the competition--colonisation model of \textcite{Tilman1994}. In our model, by contrast, all phenotypes experience the same per-capita reduction in growth due to competition. The coexistence of contrasting fire-resistance strategies among savanna trees, such as reliance on the fire resistance of above-ground structures versus their rapid regrowth after fire \parencite{Gignoux1997}, therefore requires mechanisms that are not included in our model, such as hierarchical competition, size-dependent fire survival, or spatial heterogeneity of the fire regime. Combining the evolution of fire resistance with such mechanisms, or with flammability as an additional evolving trait \parencite{Bond1995,Schwilk2002}, provides a promising avenue to investigate how fire shapes the diversity of fire-resistance strategies in savanna tree communities.

	\subsection{Grasses can benefit from fire resistance in trees, despite the tree-grass competitive interactions}\label{sec: grass benefit}

\begin{figure}
		\centering
		\includegraphics[width=0.7\linewidth]{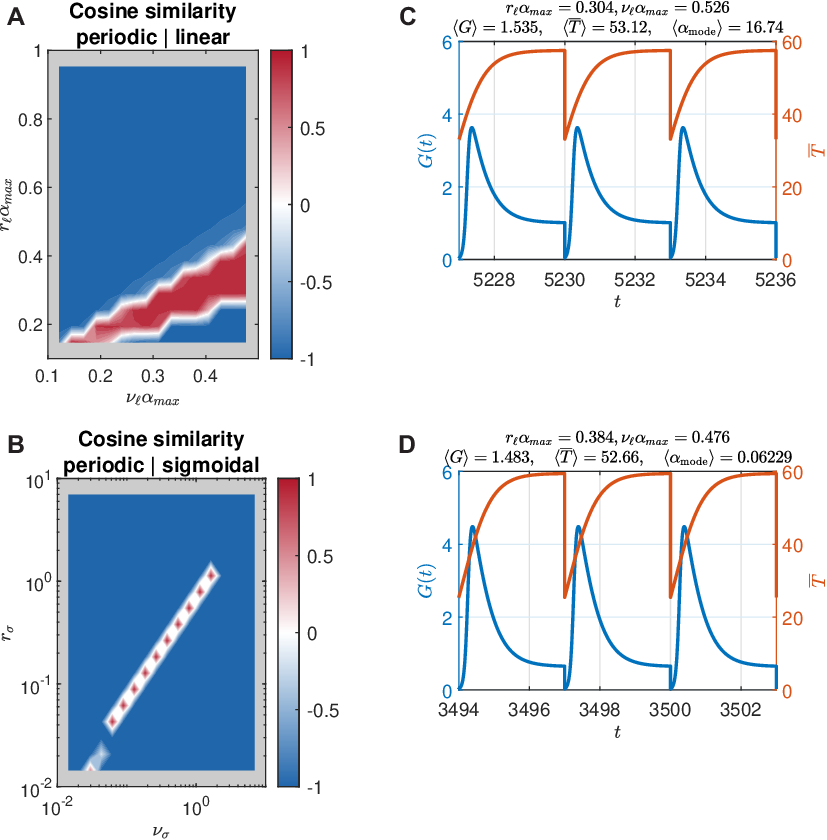}
		\caption{\textbf{Cosine similarity of grass and total tree biomass gradient in parameter space. A,B:} Heatmap of the cosine similarity $A(x,y)$, where $(x,y) = (\rlin,\nulin)$ (in A) and $(x,y) = (\rsigma,\nusigma)$ (in B), between grass and total tree biomass. \textbf{C,D:} Two examples of simulations that have reached steady state (last three periods shown), showing grass biomass (blue) and total tree biomass (red) over time in the linear regime.}\label{fig: cosine sim}
	\end{figure}

	We next explored how the evolution of tree fire resistance affected the grass biomass due to the competitive interaction. Due to the modelling assumption that grass carrying capacity is decreasing with total tree biomass, we hypothesised that average (over time) grass biomass is negatively correlated with average (over time) tree biomass. To test this, we calculated the cosine similarity of the grass biomass and total tree biomass gradients in parameter space. That is the quantity defined by
	\begin{align*}
		A(x,y) = \frac{\nabla \langle G\rangle \cdot \nabla \langle\overline{T}\rangle}{\|\nabla \langle G\rangle\| \, \|\nabla \langle\overline{T}\rangle\|}, \quad (x,y) = (\rlin,\nulin) \quad \text{or} \quad (x,y) = (\rsigma,\nusigma),
	\end{align*}
	where $\langle G\rangle$ and $\langle\overline{T}\rangle$ denote time-averaged grass and total tree biomass. This quantity measures the cosine of the angle between the direction of steepest incline of grass biomass and direction of steepest incline of total tree biomass in parameter space. This showed that for most of parameter space, cosine similarity was $A(x,y) \approx -1$, signifying a negative correlation between grass and total tree biomass as expected due to the competitive interaction. However, in both the linear and sigmoidal functional response cases, there was a parameter region in which $A(x,y) \approx 1$. The region was particularly pronounced for linear functional responses. This region was located in the parameter region in which evolution of tree fire resistance first occurred. Thus, for part of the parameter space, the average (over time) biomass of both grass and trees increased due to evolution of tree fire resistance (\Cref{fig: cosine sim}A-B). 
	
	The benefit gained by grasses despite the simultaneous benefit gained by their competitor can be understood by comparing the dynamics between fires for trees with higher and lower fire resistance (\Cref{fig: cosine sim}C,D). More fire-resistant trees suffer less damage at each fire but, owing to their lower carrying capacity, attain a lower biomass before the next fire if fires are sufficiently far apart. Since trees take a substantial part of the inter-fire interval to recover from fire damage, the former effect dominates, and time-averaged total tree biomass increases. For grasses, the reduced fire damage to trees implies a smaller competitive release immediately after a fire, and hence less post-fire grass growth. However, grasses can only partly exploit this release, because they regrow from their below-ground biomass after each fire. By contrast, the lower carrying capacity of fire-resistant trees reduces competition later in the inter-fire interval, once grass biomass has recovered, such that grasses maintain a higher biomass before the next fire. In the parameter region identified above, the latter effect outweighs the former, and time-averaged grass biomass increases. This explains why the co-increase is restricted to the vicinity of the threshold for the evolution of fire resistance: there, changes in the cost or efficiency of fire resistance alter how strongly trees are damaged by fire, but have only a small effect on time-averaged tree biomass, whereas further from the threshold, the increase in time-averaged tree biomass, and hence in competition, dominates. This mechanism relies on two factors. Firstly, fires need to be sufficiently spaced in time for trees to approach their carrying capacity between fires; indeed, repeating our parameter sweep with $\tau=0.5$ yielded no regions with positive cosine similarity for both functional responses (\Cref{fig: frequent fires summary}). Secondly, post-fire regrowth of grasses must not be instantaneous; if grass biomass instantaneously tracked its carrying capacity, which decreases linearly with total tree biomass, time-averaged grass biomass would decrease with time-averaged tree biomass, irrespective of the timing of tree growth between fires.

	\subsection{Periodic fire regimes approximate well the eco-evolutionary outcomes of vegetation-dependent fire regimes}\label{sec: random fire}
    We next tested how randomness in the fire regime affected the eco-evolutionary dynamics. We first considered fire occurrence as a Poisson process. To facilitate comparisons with the periodic fire regime, we used parameters that would result in the same average fire return time (i.e., fire arrival times were drawn from an exponential distribution with mean $\tau$). These tests showed that over sufficiently long timescales, there was no qualitative difference between the periodic and Poisson fire regime (\Cref{fig: poisson summary}). This was an unsurprising observation given our previously derived results (\Cref{sec: optimisation principle,sec: tree biomass}) which showed that the tree dynamics only depended on the number of fires and not on their precise timing. Since for the Poisson process, the fire frequency
    \begin{align*}
        \lambda = \lim_{t\rightarrow\infty}\frac{N(0,t)}{t} = \frac{1}{\tau},
    \end{align*}
    this explained why the periodic regime approximated well the Poisson regime. 

\begin{figure}
        \centering
        \includegraphics[width=\linewidth]{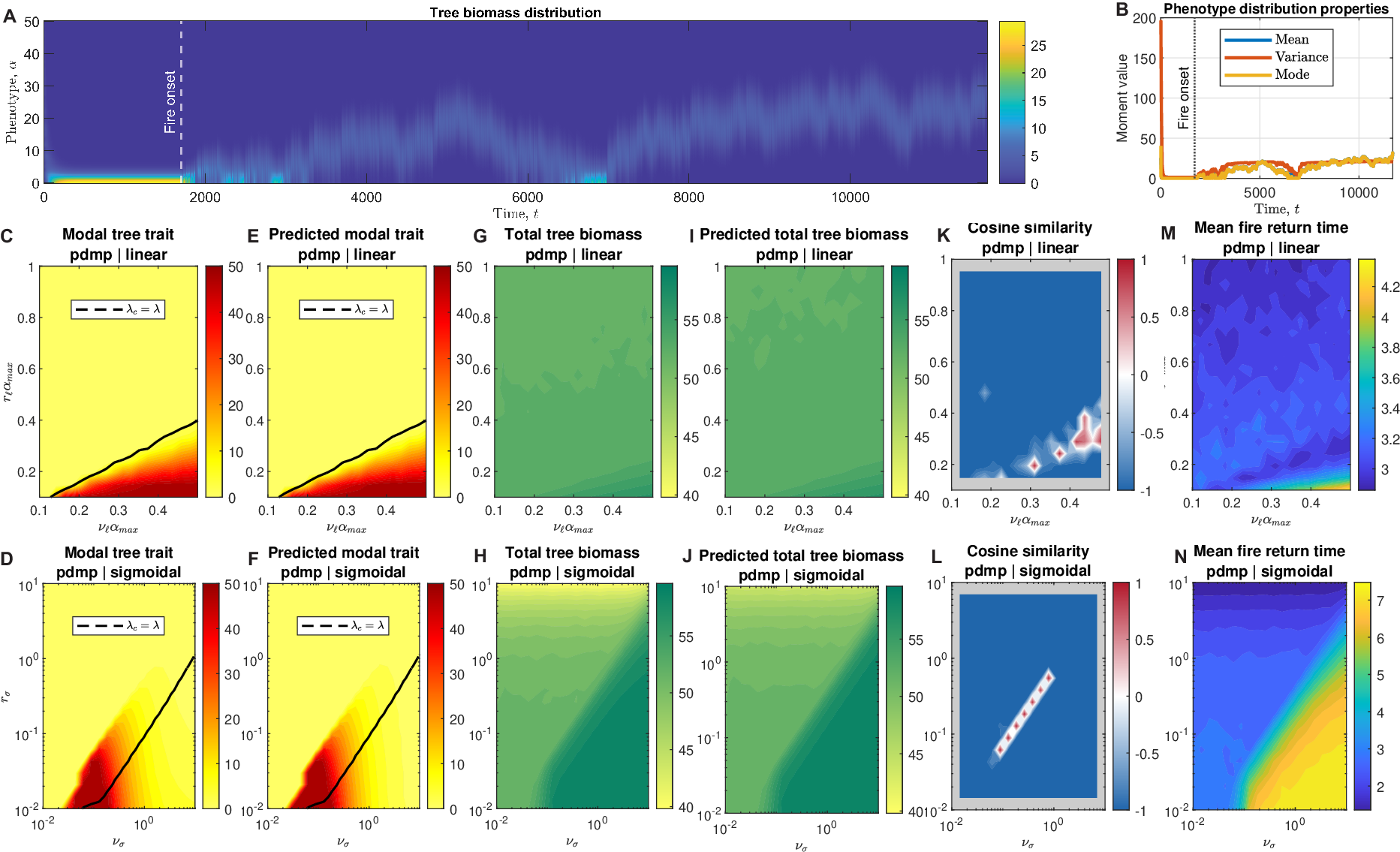}
        \caption{\textbf{Vegetation-fire feedback via a piecewise deterministic Markov process. A:} Heatmap showing tree biomass distribution across an example simulation using linear functional responses with $\rlin\alphamax=0.2$, and $\nulin\alphamax=0.3$. The simulation is run without fire to steady state (dashed line), after which the piecewise-deterministic Markov process is applied. Only the first 10,000 time units after fire onset are shown. \textbf{B:} Phenotype distribution moments over time for the simulation shown in A. \textbf{C,D:} Modal tree trait. The dashed line shows the location in parameter space where $\lambda_c=\lambda$. \textbf{E,F:} Predicted modal tree trait. Dashed line as in C,D. \textbf{G,H:} Total tree density. \textbf{I,J:} Predicted total tree density. \textbf{K,L:} Cosine similarity. \textbf{M,N:} Heatmap of the mean fire return time across the simulations. For full figure captions, see \Cref{fig: periodic fires main,fig: cosine sim}.} 
        \label{fig: pdmp data}
    \end{figure}

    Finally, we explored how a feedback between grass vegetation and fire arrival times affected the eco-evolutionary dynamics. For this, we assumed that the rate of fire occurrence increased with grass density, representing high flammability of grasses. Simulations (see \Cref{fig: pdmp data}A-B for an example) were first run to steady state in the absence of fire before the piecewise deterministic Markov process was applied and run for $10,000$ time units. A parameter sweep again showed qualitative agreement with the periodic and Poisson regimes (\Cref{fig: pdmp data}C-J). In particular, the modal tree trait could be predicted by the optimisation principle and the onset of evolution in the linear case occurred when the fire frequency
	\begin{align*}
        \lambda = \lim_{t\rightarrow\infty}\frac{N(0,t)}{t} > \lambda_c,
    \end{align*}
	noting that fire frequency is an emergent property rather than a model input due to the vegetation-fire feedback. This strengthens the claim made in \Cref{sec: optimisation principle} that the optimisation principle predicts well the modal trait for all fire frequencies. Here, we observed variation in mean fire return times due to the vegetation-fire feedback (\Cref{fig: pdmp data}K,L). The mean fire return time increased with total tree density due to the inverse correlation between total tree density and grass biomass, which was the fuel of fires. Nevertheless, we still observed the existence of a parameter region in which the cosine similarity between total tree biomass and grass biomass was positive (\Cref{fig: pdmp data}M,N). While this parameter region was less pronounced, this highlights that even with fire-vegetation feedback, grasses can benefit from fire resistance evolution in trees. Thus, more fire-resistant trees promote fires in this parameter region, which in turn favour higher fire resistance. Fire resistance then plays a role similar to that of flammability in models of the evolution of fire-related traits, in which plants promote fires that benefit themselves or their offspring relative to less flammable competitors \parencite{Bond1995,Kerr1999,Schwilk2002}, except that, in our model, trees affect the fire regime only indirectly, through grasses. Since the fire frequency depends on the vegetation, and thereby on the trait distribution, the environment affects the fitness of phenotypes through two quantities: total tree biomass and the fire frequency. The optimisation principle therefore no longer implies the pessimisation principle (\Cref{sec: tree biomass}), and evolution need not maximise tree biomass.


	\subsection{Evolution or community assembly?}\label{sec: community assembly}
	Although we have interpreted our model in evolutionary terms, it can alternatively be read as a model of community assembly along a fire-resistance axis, in which $T(t,\alpha)$ describes the biomass of tree species ordered by their fire resistance and diffusion represents immigration from a regional species pool rather than mutation. Similar trait-diffusion terms have been used in trait-based models of dryland plant communities to maintain trait variation that would otherwise be lost through competitive exclusion \parencite{Bera2021}. Nevertheless, diffusion is only an approximate representation of immigration, which would more naturally be described by a source term, because species do not change their trait values but are replaced by other species. The two interpretations also differ in their timescales. The evolution of fire resistance requires many tree generations, whereas changes in the composition and functional traits of tree communities have been observed over several decades of altered fire frequencies \parencite{Pellegrini2021}. Notably, however, in North American fire experiments, community-weighted bark investment did not change on these timescales, even though frequent burning reduced basal area less where tree species had thicker bark \parencite{Pellegrini2021}, which suggests that community reassembly along a fire-resistance axis may itself be slow. Empirical evidence exists for both processes. Phylogenetic studies have shown that fire-adaptive traits evolved repeatedly and relatively recently in savanna lineages in South America and Africa \parencite{Simon2009,Maurin2014}. At the same time, relative bark thickness is correlated with the distribution of tree species along fire-frequency gradients within landscapes \parencite{Schafer2015}, differs between savanna and forest tree species \parencite{Hoffmann2003,Hoffmann2012}, and changes abruptly along savanna--forest transitions \parencite{Dantas2013}. It therefore seems likely that both processes contribute to the fire resistance of savanna trees, with community assembly acting on shorter and evolution on longer timescales.

	Under the community-assembly interpretation, the optimisation principle (\Cref{sec: optimisation principle}) becomes an assembly rule: for a given fire frequency, the species with the highest value of $\Phi$, i.e., the species that would attain the highest time-averaged biomass in monoculture, excludes all others. Since the optimisation principle was derived in the absence of mutations, this rule holds irrespective of whether trait variation is supplied by mutation or by immigration, provided that this supply is weak compared to selection. The assembly rule is analogous to the $R^*$ rule of resource competition theory, according to which the species that reduces a single limiting resource to the lowest level excludes all others \parencite{Tilman1982}. In our model, the total tree biomass plays a role analogous to the depletion of a limiting resource, again an instance of the pessimisation principle. The two interpretations, however, differ in the robustness of one of our predictions, namely that, for sigmoidal trade-offs, fire resistance can evolve at fire frequencies below the threshold $\lambda_c$. In this case, small investments in fire resistance reduce fitness ($\Phi'(0)<0$), even though larger investments are globally optimal. Under the evolutionary interpretation, the evolution of fire resistance then requires the population to cross a fitness valley, which, in our simulations, occurred through the small, but non-zero, densities that diffusion assigns to all trait values (infinite speed of propagation). Deterministic phenotype-structured models can, however, considerably overestimate the speed of evolution compared to models that account for the loss of rare phenotypes through demographic stochasticity \parencite{Perthame2010}, and in finite populations such valley crossing may be much slower, or may not occur at all unless mutations of large effect arise. Moreover, trait diffusion assumes clonal inheritance, whereas savanna trees also reproduce sexually, although vegetative reproduction can be more successful than sexual reproduction under frequent fires \parencite{Hoffmann1998}. Under sexual reproduction, offspring trait values are commonly assumed to be distributed around the mean of their parents' trait values \parencite{Barton2017}, such that a rare phenotype on the far side of a fitness valley would mostly mate with residents and produce offspring with trait values inside the valley. A shift to the other fitness peak would then typically require the mean trait value of the population to drift across the valley, which, in finite populations, takes a time that increases approximately exponentially with the effective population size \parencite{Lande1985}. Under the community-assembly interpretation, by contrast, a regional species pool can supply species with high fire resistance directly, provided that such species exist in the pool, such that fire resistance below $\lambda_c$ can arise without the crossing of a fitness valley. This prediction is therefore more robust under the community-assembly interpretation than under the evolutionary interpretation.

	\subsection{Model limitations}\label{sec: limitations}

	Our model represents each fire by an instantaneous loss of all above-ground grass biomass and of a trait-dependent fraction of tree biomass, and this loss is identical for all fires. In reality, fires differ in their type and intensity, and these characteristics shape the selective pressure on fire resistance. \textcite{Pausas2015}, for example, argued that understorey fires select for thick bark only at the base of the trunk, that grass-fuelled crown fires select for thick bark on the whole plant, and that investment in thick bark is not adaptive under woody-fuelled crown fires. Within our framework, such differences correspond to differences in the cost and efficiency of fire resistance. Protection of the trunk base alone, for example, is likely to be cheaper than protection of the whole plant, and investment in bark confers little benefit if fires kill trees irrespective of their bark thickness. Our results suggest that such differences affect both the threshold fire frequency $\lambda_c$ and, through the shape of $\Phi$, the evolved level of fire resistance. Moreover, fire intensity commonly increases with grass fuel load \parencite{vanLangevelde2003}, which has been represented as a determinant of tree fire survival in vegetation models \parencite{Trugman2018}. Similarly, differences in disturbance regimes, including fire intensity, between African and South American savannas have been linked to differences in the prevalence of rapid height growth and bark investment as fire-escape strategies of savanna trees \parencite{DantasPausas2013}. Such variation could be incorporated into our framework. If the impact of individual fires on trees varies independently of the vegetation, the derivation in \Cref{sec: appendix optimisation principle} holds with $\ln(F_T(\alpha))$ replaced by the mean logarithmic fire survival per fire. If, however, fire intensity depends on grass biomass, tree traits affect not only the frequency but also the impact of fires, which adds a further dimension to the environmental feedback and may lead to qualitatively different evolutionary outcomes.

	Unlike the models of \textcite{Trugman2018} and \textcite{Randhawa2025}, our model has no size or age structure. This is an important limitation of our approach, because fire-induced stem mortality in savannas is typically highest in small trees, which must avoid topkill, by growing above the flames or by accumulating sufficiently thick bark, to recruit into adult size classes \parencite{Higgins2000,Lawes2011,Hoffmann2012}. Our fire survival function describes the fraction of tree biomass that remains after a fire, and thus includes partial dieback of individual trees, which can account for a substantial part of fire-induced biomass loss \parencite{Hoffmann2025}, but not the dependence of fire survival on tree size. In size-structured populations, the growth cost of fire resistance may therefore have additional consequences that our model does not capture, such as a prolonged period in vulnerable size classes. Moreover, since our model lacks such a recruitment bottleneck and the grass carrying capacity is bounded below by $pK_G$, it does not address how fire resistance affects shifts between savanna and forest states \parencite[cf.][]{Trugman2018,Randhawa2025}.

	Finally, our model also neglects spatial structure. A substantial body of modelling work has highlighted the importance of spatial dynamics for tree--grass--fire systems on ecological timescales, for example for the invasion of grassland by forest \parencite{Yatat2018b,Wuyts2023} and for the stability of savanna and forest and the location and shape of the boundaries between them \parencite{Schertzer2015,Hebert-Dufresne2018,Wuyts2019,Goel2020} (see \cite{Sterl2026} for a review). The evolution of fire resistance, however, proceeds over many tree generations, during which seed and pollen dispersal can redistribute lineages across a landscape. Since the optimisation principle depends only on the long-term number of fires experienced by a lineage, we expect selection at the scale of a single savanna ecosystem to be governed primarily by the fire frequency averaged across the landscape, such that a spatially implicit description provides a reasonable first approximation of the evolution of fire resistance. Moreover, to our knowledge, there is little evidence for systematic spatial variation in the fire resistance of individual tree species within a single savanna ecosystem; for example, trees of the same species had similarly thick bark in rocky savannas and in savanna woodlands of the Brazilian Cerrado, despite differing in other functional traits \parencite{Cassia-Silva2017}. Nevertheless, at larger spatial scales, for example along rainfall gradients or across savanna--forest mosaics, fire frequencies can differ substantially, and limited gene flow may then result in local adaptation of fire resistance. Under the community-assembly interpretation, spatial structure is likely to be more important, since tree species that differ in their bark thickness are sorted along fire-frequency gradients within landscapes \parencite{Schafer2015,Dantas2013}. Spatially explicit extensions of our model, for example using methods developed to determine selection in heterogeneous landscapes \parencite{Wickman2017}, would allow such effects to be investigated.

	\section{Conclusion}


	In conclusion, our results show that the evolution of fire resistance in savanna trees can be characterised by a simple optimisation principle, which balances the growth cost of fire resistance against its benefit for fire survival and depends on the fire regime only through the long-term fire frequency. A key implication is that the level of fire resistance of a tree population alone is an imperfect indicator of its ability to maintain biomass under recurrent fires. Since fire regimes are changing in many savannas and forests worldwide \parencite{Pellegrini2017}, extensions of our framework that account for size structure, spatial heterogeneity and further fire-related traits, such as flammability, may help to predict how the fire resistance of savanna trees, and thereby the balance between trees and grasses, responds to altered fire frequencies.

	\paragraph{Data availability:} Computational code and produced data have been archived using Zenodo \parencite{code-repo-fire}

	\paragraph{Acknowledgements:}
	AS was supported by an EPSRC Doctoral Landscape Award (EP/Z535011/1). LE and MKP were supported by a London Mathematical Society Scheme 5 grant (52417). MKP has been supported by the Center of Excellence in Complex Systems and Data Science, funded by the Department of Atomic Energy, Government of India.

	\paragraph{Author contributions:} 
	\begin{itemize}
    \item \textbf{Conceptualization:} MKP, LE
    \item \textbf{Data Curation:} AS, LE
    \item \textbf{Formal Analysis:} AS
    \item \textbf{Funding Acquisition:} MKP, LE
    \item \textbf{Investigation:} AS
    \item \textbf{Methodology:} AS, MKP, LE
    \item \textbf{Project Administration:} MKP, LE
    \item \textbf{Resources:} AS, MKP, LE
    \item \textbf{Software:} AS, LE
    \item \textbf{Supervision:} MKP, LE
    \item \textbf{Validation:} AS
    \item \textbf{Visualization:} AS, LE
    \item \textbf{Writing -- Original Draft:} LE
    \item \textbf{Writing -- Review \& Editing:} AS, MKP, LE
\end{itemize}

	\paragraph{AI declaration:}
	Claude Opus 5.5 was used to produce a first draft of \cref{fig: model}A, and to translate Python code written by AS into Matlab. It was also used to verify the validity of the mathematical analysis.

\paragraph{Rights retention statement:}
For the purpose of open access, the authors have applied a Creative Commons Attribution (CC BY) licence to any Author Accepted Manuscript version arising from this submission.

	\printbibliography

@article{Mylius1995,
	author = {Mylius, Sido D. and Diekmann, Odo},
	title = {On evolutionarily stable life histories, optimization and the need to be specific about density dependence},
	journal = {Oikos},
	year = {1995},
	volume = {74},
	number = {2},
	pages = {218--224},
	doi = {10.2307/3545651}
}

@article{Metz2008,
	author = {Metz, Johan A. J. and Mylius, Sido D. and Diekmann, Odo},
	title = {When does evolution optimize?},
	journal = {Evolutionary Ecology Research},
	year = {2008},
	volume = {10},
	number = {5},
	pages = {629--654}
}

@book{Tilman1982,
	author = {Tilman, David},
	title = {Resource Competition and Community Structure},
	series = {Monographs in Population Biology},
	volume = {17},
	publisher = {Princeton University Press},
	address = {Princeton, NJ},
	year = {1982}
}

@article{Tilman1994,
	author = {Tilman, David},
	title = {Competition and biodiversity in spatially structured habitats},
	journal = {Ecology},
	year = {1994},
	volume = {75},
	number = {1},
	pages = {2--16},
	doi = {10.2307/1939377}
}

@article{Maurin2014,
	author = {Maurin, Olivier and Davies, T. Jonathan and Burrows, John E. and Daru, Barnabas H. and Yessoufou, Kowiyou and Muasya, A. Muthama and {van der Bank}, Michelle and Bond, William J.},
	title = {Savanna fire and the origins of the `underground forests' of {Africa}},
	journal = {New Phytologist},
	year = {2014},
	volume = {204},
	number = {1},
	pages = {201--214},
	doi = {10.1111/nph.12936}
}

@article{Pellegrini2021,
	author = {Pellegrini, Adam F. A. and Refsland, Tyler K. and Averill, Colin and Terrer, C{\'e}sar and Staver, A. Carla and Brockway, Dale G. and Caprio, Anthony C. and Clatterbuck, Wayne K. and Coetsee, Corli and Haywood, James D. and Hobbie, Sarah E. and Hoffmann, William A. and Kush, John S. and Lewis, Tom and Moser, W. Keith and Overby, Steven T. and Patterson, William A. and Peay, Kabir G. and Reich, Peter B. and Ryan, Casey M. and Sayer, Mary Anne Sword and Scharenbroch, Bryant C. and Schoennagel, Tania L. and Smith, Gabriel R. and Stephan, Kirsten and Swanston, Christopher W. and Turner, Monica G. and Varner, J. Morgan and Jackson, Robert B.},
	title = {Decadal changes in fire frequencies shift tree communities and functional traits},
	journal = {Nature Ecology \& Evolution},
	year = {2021},
	volume = {5},
	number = {4},
	pages = {504--512},
	doi = {10.1038/s41559-021-01401-7}
}

@article{Dantas2013,
	author = {Dantas, Vin{\'\i}cius de L. and Batalha, Marco A. and Pausas, Juli G.},
	title = {Fire drives functional thresholds on the savanna--forest transition},
	journal = {Ecology},
	year = {2013},
	volume = {94},
	number = {11},
	pages = {2454--2463},
	doi = {10.1890/12-1629.1}
}

@article{DantasPausas2013,
	author = {Dantas, Vin{\'\i}cius de L. and Pausas, Juli G.},
	title = {The lanky and the corky: fire-escape strategies in savanna woody species},
	journal = {Journal of Ecology},
	year = {2013},
	volume = {101},
	number = {5},
	pages = {1265--1272},
	doi = {10.1111/1365-2745.12118}
}

@article{Schafer2015,
	author = {Schafer, Jennifer L. and Breslow, Bradley P. and Hohmann, Matthew G. and Hoffmann, William A.},
	title = {Relative bark thickness is correlated with tree species distributions along a fire frequency gradient},
	journal = {Fire Ecology},
	year = {2015},
	volume = {11},
	number = {1},
	pages = {74--87},
	doi = {10.4996/fireecology.1101074}
}

@article{Perthame2010,
	author = {Perthame, Beno{\^i}t and Gauduchon, Mathias},
	title = {Survival thresholds and mortality rates in adaptive dynamics: conciliating deterministic and stochastic simulations},
	journal = {Mathematical Medicine and Biology},
	year = {2010},
	volume = {27},
	number = {3},
	pages = {195--210},
	doi = {10.1093/imammb/dqp018}
}

@article{Mirrahimi2015,
	author = {Mirrahimi, Sepideh and Perthame, Beno{\^i}t and Souganidis, Panagiotis E.},
	title = {Time fluctuations in a population model of adaptive dynamics},
	journal = {Annales de l'Institut Henri Poincar{\'e} C, Analyse non lin{\'e}aire},
	year = {2015},
	volume = {32},
	number = {1},
	pages = {41--58},
	doi = {10.1016/j.anihpc.2013.10.001}
}

@Article{Longo2019,
AUTHOR = {Longo, M. and Knox, R. G. and Medvigy, D. M. and Levine, N. M. and Dietze, M. C. and Kim, Y. and Swann, A. L. S. and Zhang, K. and Rollinson, C. R. and Bras, R. L. and Wofsy, S. C. and Moorcroft, P. R.},
TITLE = {The biophysics, ecology, and biogeochemistry of functionally diverse, vertically and horizontally heterogeneous ecosystems: the Ecosystem Demography model, version 2.2 -- Part 1: Model description},
JOURNAL = {Geoscientific Model Development},
VOLUME = {12},
YEAR = {2019},
NUMBER = {10},
PAGES = {4309--4346},
URL = {https://gmd.copernicus.org/articles/12/4309/2019/},
DOI = {10.5194/gmd-12-4309-2019}
}

@article{Scholes1997,
	author = {Scholes, R. J. and Archer, S. R.},
	title = {Tree-grass interactions in savannas},
	journal = {Annual Review of Ecology and Systematics},
	year = {1997},
	volume = {28},
	pages = {517--544},
	doi = {10.1146/annurev.ecolsys.28.1.517}
}

@article{Bond2005,
	author = {Bond, William J. and Woodward, F. Ian and Midgley, Guy F.},
	title = {The global distribution of ecosystems in a world without fire},
	journal = {New Phytologist},
	year = {2005},
	volume = {165},
	number = {2},
	pages = {525--538},
	doi = {10.1111/j.1469-8137.2004.01252.x}
}

@article{Keeley2011,
	author = {Keeley, Jon E. and Pausas, Juli G. and Rundel, Philip W. and Bond, William J. and Bradstock, Ross A.},
	title = {Fire as an evolutionary pressure shaping plant traits},
	journal = {Trends in Plant Science},
	year = {2011},
	volume = {16},
	number = {8},
	pages = {406--411},
	doi = {10.1016/j.tplants.2011.04.002}
}

@article{Gignoux1997,
	author = {Gignoux, Jacques and Clobert, Jean and Menaut, Jean-Claude},
	title = {Alternative fire resistance strategies in savanna trees},
	journal = {Oecologia},
	year = {1997},
	volume = {110},
	number = {4},
	pages = {576--583},
	doi = {10.1007/s004420050198}
}

@article{Lawes2013,
	author = {Lawes, Michael J. and Midgley, Jeremy J. and Clarke, Peter J.},
	title = {Costs and benefits of relative bark thickness in relation to fire damage: a savanna/forest contrast},
	journal = {Journal of Ecology},
	year = {2013},
	volume = {101},
	number = {2},
	pages = {517--524},
	doi = {10.1111/1365-2745.12035}
}

@article{Simon2009,
	author = {Simon, Marcelo F. and Grether, Rosaura and de Queiroz, Luciano P. and Skema, Cynthia and Pennington, R. Toby and Hughes, Colin E.},
	title = {Recent assembly of the {Cerrado}, a neotropical plant diversity hotspot, by in situ evolution of adaptations to fire},
	journal = {Proceedings of the National Academy of Sciences},
	year = {2009},
	volume = {106},
	number = {48},
	pages = {20359--20364},
	doi = {10.1073/pnas.0903410106}
}

@article{Pausas2015,
	author = {Pausas, Juli G.},
	title = {Bark thickness and fire regime},
	journal = {Functional Ecology},
	year = {2015},
	volume = {29},
	number = {3},
	pages = {315--327},
	doi = {10.1111/1365-2435.12372}
}

@article{Pellegrini2017,
	author = {Pellegrini, Adam F. A. and Anderegg, William R. L. and Paine, C. E. Timothy and Hoffmann, William A. and Kartzinel, Tyler and Rabin, Sam S. and Sheil, Douglas and Franco, Augusto C. and Pacala, Stephen W.},
	title = {Convergence of bark investment according to fire and climate structures ecosystem vulnerability to future change},
	journal = {Ecology Letters},
	year = {2017},
	volume = {20},
	number = {3},
	pages = {307--316},
	doi = {10.1111/ele.12725}
}

@article{Lawes2011,
	author = {Lawes, Michael J. and Adie, Hylton and Russell-Smith, Jeremy and Murphy, Brett and Midgley, Jeremy J.},
	title = {How do small savanna trees avoid stem mortality by fire? {The} roles of stem diameter, height and bark thickness},
	journal = {Ecosphere},
	year = {2011},
	volume = {2},
	number = {4},
	pages = {art42},
	doi = {10.1890/ES10-00204.1}
}

@article{Hoffmann2012,
	author = {Hoffmann, William A. and Geiger, Erika L. and Gotsch, Sybil G. and Rossatto, Davi R. and Silva, Lucas C. R. and Lau, On Lee and Haridasan, M. and Franco, Augusto C.},
	title = {Ecological thresholds at the savanna-forest boundary: how plant traits, resources and fire govern the distribution of tropical biomes},
	journal = {Ecology Letters},
	year = {2012},
	volume = {15},
	number = {7},
	pages = {759--768},
	doi = {10.1111/j.1461-0248.2012.01789.x}
}

@article{Staver2011,
	author = {Staver, A. Carla and Archibald, Sally and Levin, Simon A.},
	title = {The global extent and determinants of savanna and forest as alternative biome states},
	journal = {Science},
	year = {2011},
	volume = {334},
	number = {6053},
	pages = {230--232},
	doi = {10.1126/science.1210465}
}

@article{Hirota2011,
	author = {Hirota, Marina and Holmgren, Milena and van Nes, Egbert H. and Scheffer, Marten},
	title = {Global resilience of tropical forest and savanna to critical transitions},
	journal = {Science},
	year = {2011},
	volume = {334},
	number = {6053},
	pages = {232--235},
	doi = {10.1126/science.1210657}
}

@article{Higgins2024,
	author = {Higgins, Steven I. and Banerjee, Swarnendu and Baudena, Mara and Bowman, David M. J. S. and Conradi, Timo and Couteron, Pierre and Kruger, Laurence M. and O'Hara, Robert B. and Williamson, Grant J.},
	title = {Reassessing the alternative ecosystem states proposition in the {African} savanna-forest domain},
	journal = {New Phytologist},
	year = {2024},
	volume = {243},
	number = {5},
	pages = {1660--1669},
	doi = {10.1111/nph.19911}
}

@article{Sankaran2004,
	author = {Sankaran, Mahesh and Ratnam, Jayashree and Hanan, Niall P.},
	title = {Tree--grass coexistence in savannas revisited -- insights from an examination of assumptions and mechanisms invoked in existing models},
	journal = {Ecology Letters},
	year = {2004},
	volume = {7},
	number = {6},
	pages = {480--490},
	doi = {10.1111/j.1461-0248.2004.00596.x}
}

@article{vanLangevelde2003,
	author = {{van Langevelde}, Frank and van de Vijver, Claudius A. D. M. and Kumar, Lalit and van de Koppel, Johan and de Ridder, Nico and van Andel, Jelte and Skidmore, Andrew K. and Hearne, John W. and Stroosnijder, Leo and Bond, William J. and Prins, Herbert H. T. and Rietkerk, Max},
	title = {Effects of fire and herbivory on the stability of savanna ecosystems},
	journal = {Ecology},
	year = {2003},
	volume = {84},
	number = {2},
	pages = {337--350},
	doi = {10.1890/0012-9658(2003)084[0337:EOFAHO]2.0.CO;2}
}

@article{Accatino2010,
	author = {Accatino, Francesco and De Michele, Carlo and Vezzoli, Renata and Donzelli, Davide and Scholes, Robert J.},
	title = {Tree--grass co-existence in savanna: interactions of rain and fire},
	journal = {Journal of Theoretical Biology},
	year = {2010},
	volume = {267},
	number = {2},
	pages = {235--242},
	doi = {10.1016/j.jtbi.2010.08.012}
}

@article{Staver2012,
	author = {Staver, A. Carla and Levin, Simon A.},
	title = {Integrating theoretical climate and fire effects on savanna and forest systems},
	journal = {The American Naturalist},
	year = {2012},
	volume = {180},
	number = {2},
	pages = {211--224},
	doi = {10.1086/666648}
}

@article{Higgins2000,
	author = {Higgins, Steven I. and Bond, William J. and Trollope, Winston S. W.},
	title = {Fire, resprouting and variability: a recipe for grass--tree coexistence in savanna},
	journal = {Journal of Ecology},
	year = {2000},
	volume = {88},
	number = {2},
	pages = {213--229},
	doi = {10.1046/j.1365-2745.2000.00435.x}
}

@article{DOdorico2006,
	author = {D'Odorico, Paolo and Laio, Francesco and Ridolfi, Luca},
	title = {A probabilistic analysis of fire-induced tree-grass coexistence in savannas},
	journal = {The American Naturalist},
	year = {2006},
	volume = {167},
	number = {3},
	pages = {E79--E87},
	doi = {10.1086/500617}
}

@article{Baudena2010,
	author = {Baudena, Mara and D'Andrea, Fabio and Provenzale, Antonello},
	title = {An idealized model for tree--grass coexistence in savannas: the role of life stage structure and fire disturbances},
	journal = {Journal of Ecology},
	year = {2010},
	volume = {98},
	number = {1},
	pages = {74--80},
	doi = {10.1111/j.1365-2745.2009.01588.x}
}

@article{TchuinteTamen2016,
	author = {{Tchuint{\'e} Tamen}, Alexis and Dumont, Yves and Tewa, Jean Jules and Bowong, Samuel and Couteron, Pierre},
	title = {Tree--grass interaction dynamics and pulsed fires: mathematical and numerical studies},
	journal = {Applied Mathematical Modelling},
	year = {2016},
	volume = {40},
	number = {11--12},
	pages = {6165--6197},
	doi = {10.1016/j.apm.2016.01.019}
}

@article{Yatat2017,
	author = {Yatat, Valaire and Couteron, Pierre and Tewa, Jean Jules and Bowong, Samuel and Dumont, Yves},
	title = {An impulsive modelling framework of fire occurrence in a size-structured model of tree--grass interactions for savanna ecosystems},
	journal = {Journal of Mathematical Biology},
	year = {2017},
	volume = {74},
	number = {6},
	pages = {1425--1482},
	doi = {10.1007/s00285-016-1060-y}
}

@article{Hoyer-Leitzel2021,
	author = {Hoyer-Leitzel, Alanna and Iams, Sarah},
	title = {Impulsive fire disturbance in a savanna model: tree--grass coexistence states, multiple stable system states, and resilience},
	journal = {Bulletin of Mathematical Biology},
	year = {2021},
	volume = {83},
	pages = {113},
	doi = {10.1007/s11538-021-00944-x}
}

@article{Beckage2011,
	author = {Beckage, Brian and Gross, Louis J. and Platt, William J.},
	title = {Grass feedbacks on fire stabilize savannas},
	journal = {Ecological Modelling},
	year = {2011},
	volume = {222},
	number = {14},
	pages = {2227--2233},
	doi = {10.1016/j.ecolmodel.2011.01.015}
}

@article{Klimasara2018,
	author = {Klimasara, Pawe{\l} and Tyran-Kami{\'n}ska, Marta},
	title = {A model for random fire induced tree-grass coexistence in savannas},
	journal = {Mathematica Applicanda},
	year = {2018},
	volume = {46},
	number = {1},
	pages = {87--96},
	doi = {10.14708/ma.v46i1.6382}
}

@article{Klimasara2023,
	author = {Klimasara, Pawe{\l} and Tyran-Kami{\'n}ska, Marta},
	title = {A model of seasonal savanna dynamics},
	journal = {SIAM Journal on Applied Mathematics},
	year = {2023},
	volume = {83},
	number = {1},
	pages = {122--143},
	doi = {10.1137/21M1461393}
}

@article{Torrassa2025,
	author = {Torrassa, Matilde and Vissio, Gabriele and D{\'i}az-Sierra, Rub{\'e}n and Magnani, Marta and Eppinga, Maarten B. and Baudena, Mara},
	title = {Functional and compositional diversity peak at intermediate fire frequencies when modeling the plant-fire feedback},
	journal = {bioRxiv},
	year = {2025},
	note = {Preprint},
	doi = {10.1101/2025.06.10.656287}
}

@article{Randhawa2025,
	author = {Randhawa, Tanveen and Rajendra, Dharanish and Patnaik, Swastik and Guttal, Vishwesha},
	title = {Higher trait diversity in savanna tree species may reduce bistability in favour of woodlands},
	journal = {Cambridge Prisms: Drylands},
	year = {2025},
	volume = {2},
	pages = {e4},
	doi = {10.1017/dry.2025.1}
}

@article{Trugman2018,
	author = {Trugman, Anna T. and Medvigy, David and Hoffmann, William A. and Pellegrini, Adam F. A.},
	title = {Sensitivity of woody carbon stocks to bark investment strategy in {Neotropical} savannas and forests},
	journal = {Biogeosciences},
	year = {2018},
	volume = {15},
	number = {1},
	pages = {233--243},
	doi = {10.5194/bg-15-233-2018}
}

@article{Scheiter2013,
	author = {Scheiter, Simon and Langan, Liam and Higgins, Steven I.},
	title = {Next-generation dynamic global vegetation models: learning from community ecology},
	journal = {New Phytologist},
	year = {2013},
	volume = {198},
	number = {3},
	pages = {957--969},
	doi = {10.1111/nph.12210}
}

@article{Bond1995,
	author = {Bond, William J. and Midgley, Jeremy J.},
	title = {Kill thy neighbour: an individualistic argument for the evolution of flammability},
	journal = {Oikos},
	year = {1995},
	volume = {73},
	number = {1},
	pages = {79--85},
	doi = {10.2307/3545728}
}

@article{Kerr1999,
	author = {Kerr, Benjamin and Schwilk, Dylan W. and Bergman, Aviv and Feldman, Marcus W.},
	title = {Rekindling an old flame: a haploid model for the evolution and impact of flammability in resprouting plants},
	journal = {Evolutionary Ecology Research},
	year = {1999},
	volume = {1},
	number = {7},
	pages = {807--833}
}

@article{Schwilk2002,
	author = {Schwilk, Dylan W. and Kerr, Benjamin},
	title = {Genetic niche-hiking: an alternative explanation for the evolution of flammability},
	journal = {Oikos},
	year = {2002},
	volume = {99},
	number = {3},
	pages = {431--442},
	doi = {10.1034/j.1600-0706.2002.11730.x}
}

@article{Schertzer2018,
	author = {Schertzer, Emmanuel and Staver, A. Carla},
	title = {Fire spread and the issue of community-level selection in the evolution of flammability},
	journal = {Journal of the Royal Society Interface},
	year = {2018},
	volume = {15},
	number = {147},
	pages = {20180444},
	doi = {10.1098/rsif.2018.0444}
}

@article{Uyehara2018,
	author = {Uyehara, Isaac Kazuo and Pacala, Stephen W.},
	title = {The role of succession in the evolution of flammability},
	journal = {Theoretical Ecology},
	year = {2018},
	volume = {11},
	number = {3},
	pages = {291--303},
	doi = {10.1007/s12080-018-0366-3}
}

@article{Iwasa1997,
	author = {Iwasa, Yoh and Kubo, Takuya},
	title = {Optimal size of storage for recovery after unpredictable disturbances},
	journal = {Evolutionary Ecology},
	year = {1997},
	volume = {11},
	number = {1},
	pages = {41--65},
	doi = {10.1023/A:1018483429029}
}

@article{Enright1998,
	author = {Enright, Neal J. and Marsula, Riikka and Lamont, Byron B. and Wissel, Christian},
	title = {The ecological significance of canopy seed storage in fire-prone environments: a model for non-sprouting shrubs},
	journal = {Journal of Ecology},
	year = {1998},
	volume = {86},
	number = {6},
	pages = {946--959},
	doi = {10.1046/j.1365-2745.1998.00312.x}
}

@article{Tonnabel2012,
	author = {Tonnabel, Jeanne and Van Dooren, Tom J. M. and Midgley, Jeremy J. and Haccou, Patsy and Mignot, Agn{\`e}s and Ronce, Oph{\'e}lie and Olivieri, Isabelle},
	title = {Optimal resource allocation in a serotinous non-resprouting plant species under different fire regimes},
	journal = {Journal of Ecology},
	year = {2012},
	volume = {100},
	number = {6},
	pages = {1464--1474},
	doi = {10.1111/j.1365-2745.2012.02023.x}
}

@article{Vincenzi2014,
	author = {Vincenzi, Simone and Piotti, Andrea},
	title = {Evolution of serotiny in maritime pine ({Pinus pinaster}) in the light of increasing frequency of fires},
	journal = {Plant Ecology},
	year = {2014},
	doi = {10.1007/s11258-014-0342-y},
	pages = {689 - 701},
	volume = {215},
	number = {7}
}

@article{Jackson1999,
	author = {Jackson, James F. and Adams, Dean C. and Jackson, Ursula B.},
	title = {Allometry of constitutive defense: a model and a comparative test with tree bark and fire regime},
	journal = {The American Naturalist},
	year = {1999},
	volume = {153},
	number = {6},
	pages = {614--632},
	doi = {10.1086/303201}
}

@article{Hoffmann2025,
	author = {Hoffmann, William A. and Flake, Samuel W. and Durigan, Giselda},
	title = {All or nothing? {The} importance of considering partial dieback for tree responses to fire},
	journal = {Trees},
	year = {2025},
	volume = {39},
	pages = {92},
	doi = {10.1007/s00468-025-02669-z}
}

@article{Lande1976,
	author = {Lande, Russell},
	title = {Natural selection and random genetic drift in phenotypic evolution},
	journal = {Evolution},
	year = {1976},
	volume = {30},
	number = {2},
	pages = {314--334},
	doi = {10.1111/j.1558-5646.1976.tb00911.x}
}

@article{Lande1985,
	author = {Lande, Russell},
	title = {Expected time for random genetic drift of a population between stable phenotypic states},
	journal = {Proceedings of the National Academy of Sciences of the United States of America},
	year = {1985},
	volume = {82},
	number = {22},
	pages = {7641--7645},
	doi = {10.1073/pnas.82.22.7641}
}

@article{Metz1992,
	author = {Metz, Johan A. J. and Nisbet, Roger M. and Geritz, Stefan A. H.},
	title = {How should we define `fitness' for general ecological scenarios?},
	journal = {Trends in Ecology \& Evolution},
	year = {1992},
	volume = {7},
	number = {6},
	pages = {198--202},
	doi = {10.1016/0169-5347(92)90073-K}
}

@article{Geritz1998,
	author = {Geritz, Stefan A. H. and Kisdi, {\'E}va and Mesz{\'e}na, G{\'e}za and Metz, Johan A. J.},
	title = {Evolutionarily singular strategies and the adaptive growth and branching of the evolutionary tree},
	journal = {Evolutionary Ecology},
	year = {1998},
	volume = {12},
	number = {1},
	pages = {35--57},
	doi = {10.1023/A:1006554906681}
}

@article{DeAngelis2005,
	author = {DeAngelis, Donald L. and Mooij, Wolf M.},
	title = {Individual-based modeling of ecological and evolutionary processes},
	journal = {Annual Review of Ecology, Evolution, and Systematics},
	year = {2005},
	volume = {36},
	pages = {147--168},
	doi = {10.1146/annurev.ecolsys.36.102003.152644}
}

@article{Diekmann2005,
	author = {Diekmann, Odo and Jabin, Pierre-Emmanuel and Mischler, St{\'e}phane and Perthame, Beno{\^i}t},
	title = {The dynamics of adaptation: an illuminating example and a {Hamilton--Jacobi} approach},
	journal = {Theoretical Population Biology},
	year = {2005},
	volume = {67},
	number = {4},
	pages = {257--271},
	doi = {10.1016/j.tpb.2004.12.003}
}

@article{Champagnat2006,
	author = {Champagnat, Nicolas and Ferri{\`e}re, R{\'e}gis and M{\'e}l{\'e}ard, Sylvie},
	title = {Unifying evolutionary dynamics: from individual stochastic processes to macroscopic models},
	journal = {Theoretical Population Biology},
	year = {2006},
	volume = {69},
	number = {3},
	pages = {297--321},
	doi = {10.1016/j.tpb.2005.10.004}
}

@article{FigueroaIglesias2018,
	author = {{Figueroa Iglesias}, Susely and Mirrahimi, Sepideh},
	title = {Long time evolutionary dynamics of phenotypically structured populations in time-periodic environments},
	journal = {SIAM Journal on Mathematical Analysis},
	year = {2018},
	volume = {50},
	number = {5},
	pages = {5537--5568},
	doi = {10.1137/18M1175185}
}

@article{Ardaseva2020,
	author = {Arda{\v{s}}eva, Aleksandra and Gatenby, Robert A. and Anderson, Alexander R. A. and Byrne, Helen M. and Maini, Philip K. and Lorenzi, Tommaso},
	title = {Evolutionary dynamics of competing phenotype-structured populations in periodically fluctuating environments},
	journal = {Journal of Mathematical Biology},
	year = {2020},
	volume = {80},
	number = {3},
	pages = {775--807},
	doi = {10.1007/s00285-019-01441-5}
}

@article{Hoffmann2003,
	author = {Hoffmann, William A. and Orthen, Birgit and do Nascimento, Paula Kielse Vargas},
	title = {Comparative fire ecology of tropical savanna and forest trees},
	journal = {Functional Ecology},
	year = {2003},
	volume = {17},
	number = {6},
	pages = {720--726},
	doi = {10.1111/j.1365-2435.2003.00796.x}
}

@article{Rossatto2009,
	author = {Rossatto, Davi R. and Hoffmann, William A. and Franco, Augusto C.},
	title = {Differences in growth patterns between co-occurring forest and savanna trees affect the forest--savanna boundary},
	journal = {Functional Ecology},
	year = {2009},
	volume = {23},
	number = {4},
	pages = {689--698},
	doi = {10.1111/j.1365-2435.2009.01568.x}
}

@article{Scalon2020,
	author = {Scalon, Marina Corr{\^e}a and Domingos, Fabr{\'\i}cius M. C. B. and da Cruz, Wesley Jonatar Alves and {Marimon Junior}, Ben Hur and Marimon, Beatriz Schwantes and Oliveras, Imma},
	title = {Diversity of functional trade-offs enhances survival after fire in {Neotropical} savanna species},
	journal = {Journal of Vegetation Science},
	year = {2020},
	volume = {31},
	number = {1},
	pages = {139--150},
	doi = {10.1111/jvs.12823}
}

@article{Yatat2018b,
	author = {Yatat, Valaire and Couteron, Pierre and Dumont, Yves},
	title = {Spatially explicit modelling of tree--grass interactions in fire-prone savannas: a partial differential equations framework},
	journal = {Ecological Complexity},
	year = {2018},
	volume = {36},
	pages = {290--313},
	doi = {10.1016/j.ecocom.2017.06.004}
}

@article{Wuyts2023,
	author = {Wuyts, Bert and Sieber, Jan},
	title = {Emergent structure and dynamics of tropical forest--grassland landscapes},
	journal = {Proceedings of the National Academy of Sciences},
	year = {2023},
	volume = {120},
	number = {45},
	pages = {e2211853120},
	doi = {10.1073/pnas.2211853120}
}

@article{Schertzer2015,
	author = {Schertzer, Emmanuel and Staver, A. Carla and Levin, Simon A.},
	title = {Implications of the spatial dynamics of fire spread for the bistability of savanna and forest},
	journal = {Journal of Mathematical Biology},
	year = {2015},
	volume = {70},
	number = {1--2},
	pages = {329--341},
	doi = {10.1007/s00285-014-0757-z}
}

@article{Hebert-Dufresne2018,
	author = {H{\'e}bert-Dufresne, Laurent and Pellegrini, Adam F. A. and Bhat, Uttam and Redner, Sidney and Pacala, Stephen W. and Berdahl, Andrew M.},
	title = {Edge fires drive the shape and stability of tropical forests},
	journal = {Ecology Letters},
	year = {2018},
	volume = {21},
	number = {6},
	pages = {794--803},
	doi = {10.1111/ele.12942}
}

@article{Wuyts2019,
	author = {Wuyts, Bert and Champneys, Alan R. and Verschueren, Nicol{\'a}s and House, Jo I.},
	title = {Tropical tree cover in a heterogeneous environment: a reaction-diffusion model},
	journal = {PLoS ONE},
	year = {2019},
	volume = {14},
	number = {6},
	pages = {e0218151},
	doi = {10.1371/journal.pone.0218151}
}

@article{Goel2020,
	author = {Goel, Nikunj and Guttal, Vishwesha and Levin, Simon A. and Staver, A. Carla},
	title = {Dispersal increases the resilience of tropical savanna and forest distributions},
	journal = {The American Naturalist},
	year = {2020},
	volume = {195},
	number = {5},
	pages = {833--850},
	doi = {10.1086/708270}
}

@article{Abrams2001,
	author = {Abrams, Peter A.},
	title = {Modelling the adaptive dynamics of traits involved in inter- and intraspecific interactions: an assessment of three methods},
	journal = {Ecology Letters},
	year = {2001},
	volume = {4},
	number = {2},
	pages = {166--175},
	doi = {10.1046/j.1461-0248.2001.00199.x}
}

@article{Eigentler2025,
	author = {Eigentler, Lukas and Reinhold, Klaus},
	title = {Maintenance and evolution of phenotypic variance in a prey defence trait examined with a dynamic predator--prey model for clonal populations},
	journal = {Journal of Evolutionary Biology},
	year = {2025},
	volume = {38},
	number = {10},
	pages = {1322--1334},
	doi = {10.1093/jeb/voaf082}
}

@article{Sterl2026,
	author = {Sterl, Xenia and Weinans, Els and van der Kaaden, Anna-Selma and Doelman, Arjen and Rietkerk, Max},
	title = {A review of dynamics in spatial savanna models},
	journal = {Ecological Modelling},
	year = {2026},
	volume = {517},
	pages = {111621},
	doi = {10.1016/j.ecolmodel.2026.111621}
}

@article{Holdo2023,
	author = {Holdo, Ricardo M. and Nippert, Jesse B.},
	title = {Linking resource- and disturbance-based models to explain tree--grass coexistence in savannas},
	journal = {New Phytologist},
	year = {2023},
	volume = {237},
	number = {6},
	pages = {1966--1979},
	doi = {10.1111/nph.18648}
}

@article{Yatat2018a,
	author = {{Yatat Djeumen}, Ivric Valaire and {Tchuint{\'e} Tamen}, Alexis and Dumont, Yves and Couteron, Pierre},
	title = {A tribute to the use of minimalistic spatially-implicit models of savanna vegetation dynamics to address broad spatial scales in spite of scarce data},
	journal = {Biomath},
	year = {2018},
	volume = {7},
	number = {2},
	pages = {1812167},
	doi = {10.11145/j.biomath.2018.12.167}
}

@book{Cocozza-Thivent2021,
	location = {Cham},
	title = {Markov Renewal and Piecewise Deterministic Processes},
	volume = {100},
	rights = {https://www.springer.com/tdm},
	isbn = {978-3-030-70446-9 978-3-030-70447-6},
	url = {https://link.springer.com/10.1007/978-3-030-70447-6},
	doi = {10.1007/978-3-030-70447-6},
	series = {Probability Theory and Stochastic Modelling},
	publisher = {Springer International Publishing},
	author = {Cocozza-Thivent, Christiane},
	urldate = {2026-10-21},
	date = {2021},
	langid = {english},
}

@article{Davis1984,
	title = {Piecewise-{Deterministic} {Markov} {Processes}: {A} {General} {Class} of {Non}-{Diffusion} {Stochastic} {Models}},
	volume = {46},
	copyright = {https://academic.oup.com/journals/pages/open\_access/funder\_policies/chorus/standard\_publication\_model},
	issn = {1369-7412, 1467-9868},
	shorttitle = {Piecewise-{Deterministic} {Markov} {Processes}},
	url = {https://academic.oup.com/jrsssb/article/46/3/353/7028122},
	doi = {10.1111/j.2517-6161.1984.tb01308.x},
	language = {en},
	number = {3},
	urldate = {2026-11-11},
	journal = {Journal of the Royal Statistical Society Series B: Statistical Methodology},
	author = {Davis, M. H. A.},
	month = jul,
	year = {1984},
	pages = {353--376},
}

@article{Hiers2021,
	title = {Grass bud responses to fire in a semiarid savanna system},
	volume = {11},
	issn = {2045-7758, 2045-7758},
	url = {https://onlinelibrary.wiley.com/doi/10.1002/ece3.7516},
	doi = {10.1002/ece3.7516},
	language = {en},
	number = {11},
	urldate = {2026-11-12},
	journal = {Ecology and Evolution},
	author = {Hiers, Quinn A. and Treadwell, Morgan L. and Dickinson, Matthew B. and Kavanagh, Kathleen L. and Lodge, Alexandra G. and Starns, Heath D. and Tolleson, Doug R. and Twidwell, Dirac and Wonkka, Carissa L. and Rogers, William E.},
	month = jun,
	year = {2021},
	pages = {6620--6633},
}

@article{Magnani2023,
	title = {Fire {Responses} {Shape} {Plant} {Communities} in a {Minimal} {Model} for {Fire} {Ecosystems} across the {World}},
	volume = {202},
	issn = {0003-0147, 1537-5323},
	url = {https://www.journals.uchicago.edu/doi/10.1086/725391},
	doi = {10.1086/725391},
	language = {en},
	number = {3},
	urldate = {2026-11-17},
	journal = {The American Naturalist},
	author = {Magnani, Marta and Díaz-Sierra, Rubén and Sweeney, Luke and Provenzale, Antonello and Baudena, Mara},
	month = sep,
	year = {2023},
	pages = {E83--E103},
}

@article{Bera2021,
	title = {Linking spatial self-organization to community assembly and biodiversity},
	volume = {10},
	issn = {2050-084X},
	url = {https://elifesciences.org/articles/73819},
	doi = {10.7554/eLife.73819},
	language = {en},
	urldate = {2026-11-17},
	journal = {eLife},
	author = {Bera, Bidesh K and Tzuk, Omer and Bennett, Jamie Jr and Meron, Ehud},
	month = sep,
	year = {2021},
	pages = {e73819},
}

@article{Wickman2017,
	title = {Determining {Selection} across {Heterogeneous} {Landscapes}: {A} {Perturbation}-{Based} {Method} and {Its} {Application} to {Modeling} {Evolution} in {Space}},
	volume = {189},
	issn = {0003-0147, 1537-5323},
	shorttitle = {Determining {Selection} across {Heterogeneous} {Landscapes}},
	url = {https://www.journals.uchicago.edu/doi/10.1086/690908},
	doi = {10.1086/690908},
	language = {en},
	number = {4},
	urldate = {2026-11-17},
	journal = {The American Naturalist},
	author = {Wickman, Jonas and Diehl, Sebastian and Blasius, Bernd and Klausmeier, Christopher A. and Ryabov, Alexey B. and Brännström, Åke},
	month = apr,
	year = {2017},
	pages = {381--395},
}

@article{Cassia-Silva2017,
	author = {C{\'a}ssia-Silva, Cibele de and Cianciaruso, Marcus V. and Maracahipes, Leandro and Collevatti, Rosane G.},
	title = {When the same is not the same: phenotypic variation reveals different plant ecological strategies within species occurring in distinct {Neotropical} savanna habitats},
	journal = {Plant Ecology},
	year = {2017},
	volume = {218},
	number = {10},
	pages = {1221--1231},
	doi = {10.1007/s11258-017-0765-3}
}

@article{Hoffmann1998,
	author = {Hoffmann, William A.},
	title = {Post-burn reproduction of woody plants in a neotropical savanna: the relative importance of sexual and vegetative reproduction},
	journal = {Journal of Applied Ecology},
	year = {1998},
	volume = {35},
	number = {3},
	pages = {422--433},
	doi = {10.1046/j.1365-2664.1998.00321.x}
}

@article{Barton2017,
	author = {Barton, Nick H. and Etheridge, Alison M. and V{\'e}ber, Amandine},
	title = {The infinitesimal model: definition, derivation, and implications},
	journal = {Theoretical Population Biology},
	year = {2017},
	volume = {118},
	pages = {50--73},
	doi = {10.1016/j.tpb.2017.06.001}
}

@software{code-repo-fire,
  author       = {Lukas Eigentler},
  title        = {Code-repository-for-Sims-et-al-fire-evolution:
                   Initial release
                  },
  month        = dec,
  year         = 2026,
  publisher    = {Zenodo},
  version      = {v1.0},
  doi          = {10.5281/zenodo.25419973},
  url          = {https://doi.org/10.5281/zenodo.25419973},
}

	\clearpage

\appendix
\renewcommand{\thefigure}{A\arabic{figure}}
\setcounter{figure}{0}

\section{Optimisation principle derivation}\label{sec: appendix optimisation principle}
The optimisation principle on which \Cref{sec: optimisation principle} is based can be derived as follows. First, note that assuming no mutations ($\varepsilon = 0$), we have
	\begin{align}\label{eq: log growth between fires}
		\frac{\partial}{\partial t}\Big(\ln\left(T(t,\alpha)\right)\Big) = r_T(\alpha) - \frac{r_T(0)}{K_T}\overline{T}(t)
	\end{align}
	between fires. At a fire, denoting by $T^-(\alpha)$ the tree density just before the fire and by $T^+(\alpha)$ the tree density just after the fire, we have
	\begin{align}
		T^+(\alpha) = F_T(\alpha)T^-(\alpha) \quad &\Longrightarrow \quad \ln\left(T^+(\alpha)\right) = \ln\left(F_T(\alpha)\right) + \ln\left(T^-(\alpha)\right) \nonumber \\
		&\Longleftrightarrow \quad \ln\left(T^+(\alpha)\right) - \ln\left(T^-(\alpha)\right) = \ln\left(F_T(\alpha)\right), \label{eq: log loss at fire}
	\end{align}
	i.e.\ $\ln\left(T(\alpha)\right)$ changes by $\ln\left(F_T(\alpha)\right) < 0$ at each fire.
 
	Combined, the change of tree biomass between two time points $t_1 > t_0$, with $N(t_0, t_1) \in \N$ fires occurring in $[t_0, t_1]$, can be obtained by integrating \eqref{eq: log growth between fires} over $[t_0, t_1]$ and adding the fire loss, defined by \eqref{eq: log loss at fire}, $N$ times. This gives
	\begin{align}\label{eq: ln tree diff}
		\ln\left(\frac{T(t_1,\alpha)}{T(t_0,\alpha)}\right) = \ln\left(T(t_1,\alpha)\right) - \ln\left(T(t_0,\alpha)\right) = r_T(\alpha)(t_1 - t_0) - \frac{r_T(0)}{K_T}\int_{t_0}^{t_1} \overline{T}(t) \dif t + N(t_0,t_1)\ln\left(F_T(\alpha)\right).
	\end{align}
	Further, considering two different trait values $\alpha_1 \neq \alpha_2$, and setting $t_0 = 0$, $t_1 = t$ gives
	\begin{align*}
		\ln\left(\frac{T(t,\alpha_1)}{T(t,\alpha_2)}\right) - \ln\left(\frac{T(0,\alpha_1)}{T(0,\alpha_2)}\right)
		&= \ln\left(\frac{T(t,\alpha_1)T(0,\alpha_2)}{T(t,\alpha_2)T(0,\alpha_1)}\right)
		= \ln\left(\frac{T(t,\alpha_1)}{T(0,\alpha_1)}\right) - \ln\left(\frac{T(t,\alpha_2)}{T(0,\alpha_2)}\right) \\
		&= \left(r_T(\alpha_1) - r_T(\alpha_2)\right)t + N(0,t)\ln\left(\frac{F_T(\alpha_1)}{F_T(\alpha_2)}\right),
	\end{align*}
	since the competition terms involving $\overline{T}$ are identical for both trait values and cancel. Division by $t$ and taking the limit $t\to\infty$ gives
	\begin{align*}
		\lim_{t\to\infty} \frac{1}{t}\ln\left(\frac{T(t,\alpha_1)}{T(t,\alpha_2)}\right)
		&= r_T(\alpha_1) - r_T(\alpha_2) + \lim_{t\to\infty}\frac{N(0,t)}{t}\Big(\ln\left(F_T(\alpha_1)\right) - \ln\left(F_T(\alpha_2)\right)\Big) \\
		&= \Phi(\alpha_1) - \Phi(\alpha_2),
	\end{align*}
	using that $\lim_{t\to\infty}\frac{N(0,t)}{t} = \lambda$ describes the fire frequency.
 
	Thus, if $\Phi(\alpha_1) - \Phi(\alpha_2) =: \delta$, then for large $t$,
	\begin{align*}
		\ln\left(\frac{T(t,\alpha_1)}{T(t,\alpha_2)}\right) \approx \delta t \quad \Longleftrightarrow \quad \frac{T(t,\alpha_1)}{T(t,\alpha_2)} \approx e^{\delta t},
	\end{align*}
	i.e.\ the ratio of tree phenotype densities grows or shrinks exponentially according to the sign of $\delta$. Hence, in the long term, the phenotype that maximises $\Phi$ outgrows all other phenotypes and, for small mutation rates, the trait distribution concentrates around this maximiser. Notably, this derivation does not require fires to occur periodically; it holds for any sequence of fire times, provided that $\lambda=\lim_{t\to\infty}N(0,t)/t$ denotes the long-term fire frequency.

	In \Cref{sec: optimisation principle}, we also use that the modal trait evolves towards non-zero fire resistance if
\begin{align*}
	\Phi'(0)>0 \Longleftrightarrow \lambda>\lambda_c:=-\frac{r_T'(0)F_T(0)}{F_T'(0)},
\end{align*}
and claim that this condition is sufficient, but not necessary. This can be shown as follows.
	Evolution towards non-zero modal trait values can also occur if $\Phi'(0)<0$ ($\lambda<\lambda_c$), provided that $\alpha=0$ is not the global maximum of $\Phi$ and that mutations carry trait values across the resulting fitness valley, that is, if
	
    \begin{align}
    	& \Phi(\alpha) = r_T(\alpha) + \lambda \ln(F_T(\alpha)) > r_T(0) + \lambda \ln(F_T(0)) = \Phi(0) \nonumber \\
    	\iff & \lambda > \Lambda(\alpha) := \frac{r_T(0) - r_T(\alpha)}{\ln(F_T(\alpha)) - \ln(F_T(0))}. \label{eq:Lambda}
    \end{align}
    This is impossible for linear functional responses because the condition becomes
    \begin{equation}
    	\lambda > \Lambda(\alpha) = \frac{\rlin \alpha}{\ln\left(\frac{F_{T,\min} + \nulin \alpha}{F_{T,\min}}\right)}
    	= \frac{\rlin \alpha}{\ln\left(1 + \frac{\nulin \alpha}{F_{T,\min}}\right)}
    	\geq \frac{\rlin F_{T,\min}}{\nulin},
    \end{equation}
    using that $\ln(1+x)\le x$ for $x>-1$. But since for linear functional responses
    \begin{equation}
    	\lambda_c = -\frac{r_T'(0) F_T(0)}{F_T'(0)} = \frac{\rlin F_{T,\min}}{\nulin},
    	\label{eq:lambda_c_linear}
    \end{equation}
    this contradicts $\lambda < \lambda_c$. Thus evolution of fire resistance only occurs if $\lambda>\lambda_c$ (\Cref{fig: periodic fires main}A,C). For sigmoidal functional responses $\Lambda(\alpha)<\lambda<\lambda_c$ is possible for some $\alpha \ne 0$ and thus evolution towards fire resistance occurred for a larger parameter range than predicted by $\lambda>\lambda_c$ (\Cref{fig: periodic fires main}B,D).

	For linear functional responses, $\Phi$ is moreover concave, such that the modal trait is attained at the upper bound of the trait space if $\Phi'(\alphamax)\ge0$, i.e.\ if $\lambda/\lambda_c\ge F_T(\alphamax)/F_T(0)$, the ratio of maximal to minimal fire survival. This explains why the modal trait was attained at the upper bound for low costs of fire resistance (\Cref{fig: periodic fires main}A). By contrast, $\lambda_c$ depends only on the trade-off at $\alpha=0$, such that the onset of the evolution of fire resistance does not depend on the choice of $\alphamax$.

	\section{Derivation of average tree biomass}
	Denoting the mean (over time) total tree biomass
    \begin{equation}
    	\langle \overline{T} \rangle(\lambda) = \lim_{t \to \infty} \frac{1}{t} \int_0^t \overline{T}(s) \dif s,
    	\label{eq:mean_tree_biomass_def}
    \end{equation}
    we assumed a tree population with the same trait value $\alpha$ across the entire population.
    From \eqref{eq: ln tree diff}, we have
    \begin{equation}
    	\ln(\overline{T}(t)) - \ln(\overline{T}(0)) = r_T(\alpha) t - \frac{r_T(0)}{K_T} \int_0^t \overline{T}(s) \dif s + N(0,t) \ln(F_T(\alpha)).
    \end{equation}
    Division by $t$ and taking $t \to \infty$ gives
    \begin{equation}
    	0 = r_T(\alpha) - \frac{r_T(0)}{K_T} \langle \overline{T} \rangle(\lambda) + \lambda \ln(F_T(\alpha)),
    \end{equation}
    where the LHS is zero because $0 < \overline{T}(t) < K_T$ if $0 < \overline{T}(0) < K_T$. Hence
    \begin{equation*}
    	\langle \overline{T} \rangle(\lambda) = \frac{K_T}{r_T(0)} \bigl( r_T(\alpha) + \lambda \ln(F_T(\alpha)) \bigr) = \frac{K_T}{r_T(0)} \Phi(\alpha;\lambda).
    \end{equation*}
    Since the fitness function $\Phi(\alpha;\lambda)$ was decreasing with increasing fire resistance cost and increasing with increasing fire resistance efficiency, this highlights that this simplified setting (no mutations, all trees same trait) approximates well our observed data. This also highlights that evolution maximises total tree biomass rather than fire resistance.

\section{Appendix figures}
\clearpage
	\begin{figure}
		\centering
		\includegraphics[width = \linewidth]{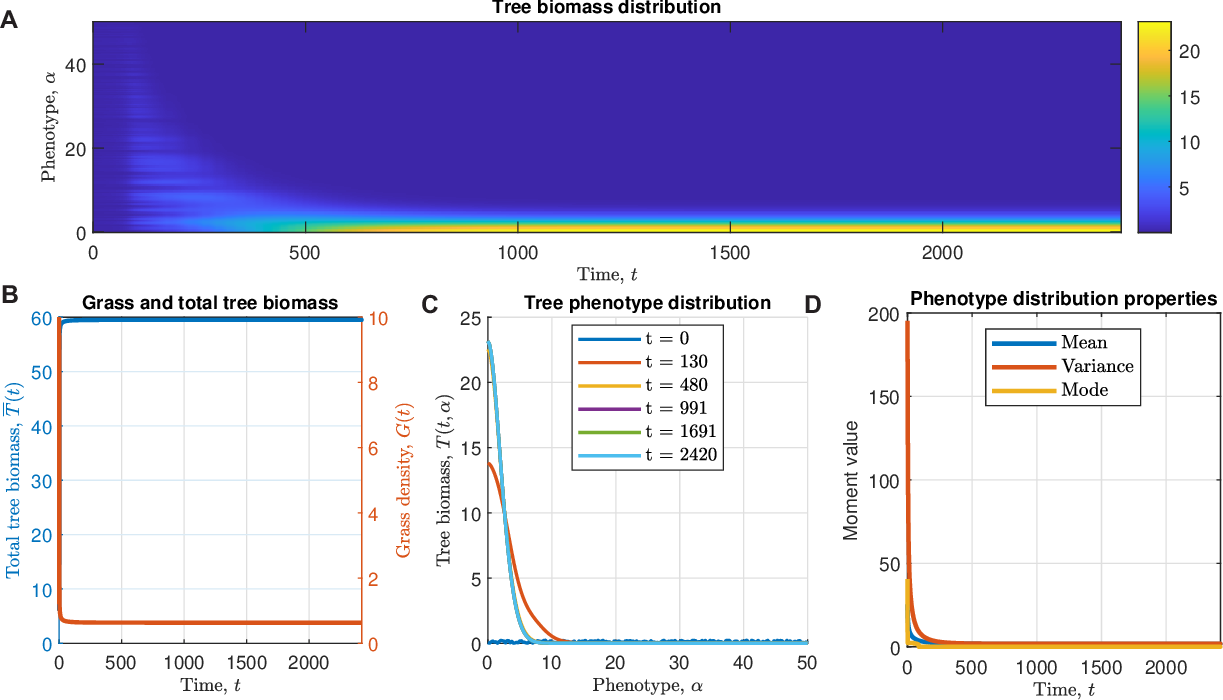}
		\caption{\textbf{Model dynamics in the absence of fire.} \textbf{A:} Heat map showing tree biomass over time and trait space \textbf{B:} Grass and total tree biomass over time. Note the different axis limits. \textbf{C:} Snapshots of tree phenotype distribution at selected time points. \textbf{D:} Tree phenotype distribution properties over time. This simulation used a sigmoidal functional response.}\label{fig: no fire sigmoidal}
	\end{figure}

	\begin{figure}
		\centering
		\includegraphics[width = \linewidth]{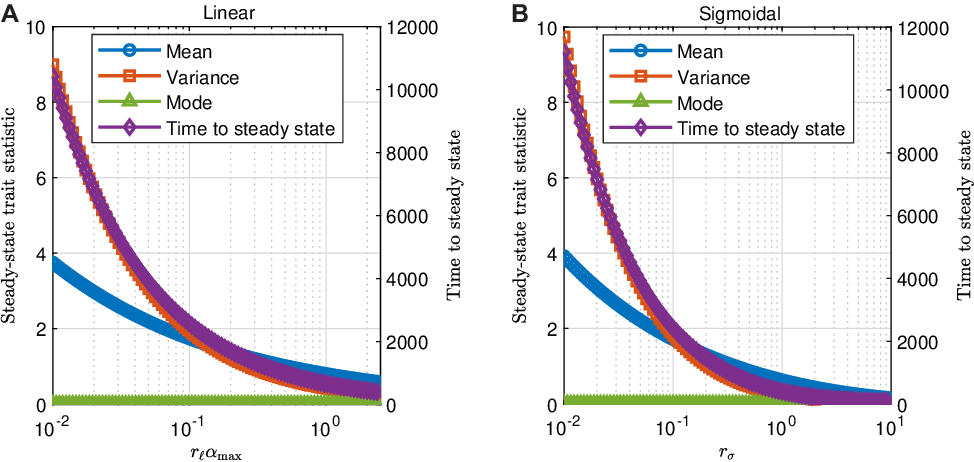}
		\caption{\textbf{Parameter sweeps in the absence of fires.} \textbf{A:} Mean, variance and mode of the steady-state tree phenotype distribution (left axis) and the time to steady state (right axis) as functions of the cost of fire resistance. The simulations used a linear functional response in tree growth rate. \textbf{B:} As A, but for sigmoidal functional response.}\label{fig: 1d bifurcation no fire}
	\end{figure}
	

	\begin{figure}
        \centering
        \includegraphics[width=\linewidth]{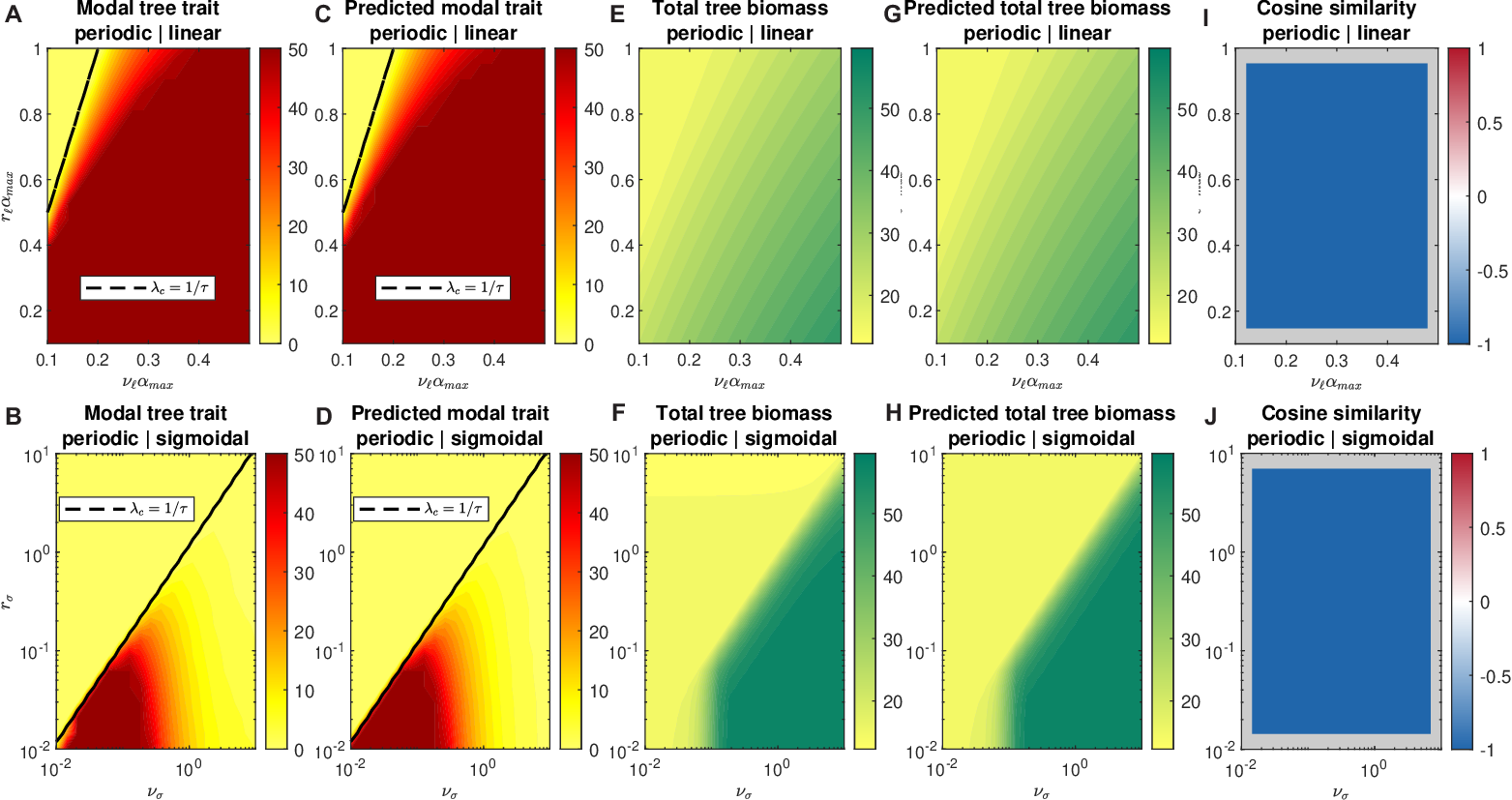}
        \caption{\textbf{Periodic fire regime with frequent fires, $\tau = 0.5$. A,B:} Modal tree trait. \textbf{C,D:} Predicted modal tree trait. \textbf{E,F:} Total tree density. \textbf{G,H:} Predicted total tree biomass. \textbf{I,J:} Cosine similarity. For full figure captions, see \Cref{fig: periodic fires main,fig: cosine sim}.}
        \label{fig: frequent fires summary}
    \end{figure}

    \begin{figure}
        \centering
        \includegraphics[width=\linewidth]{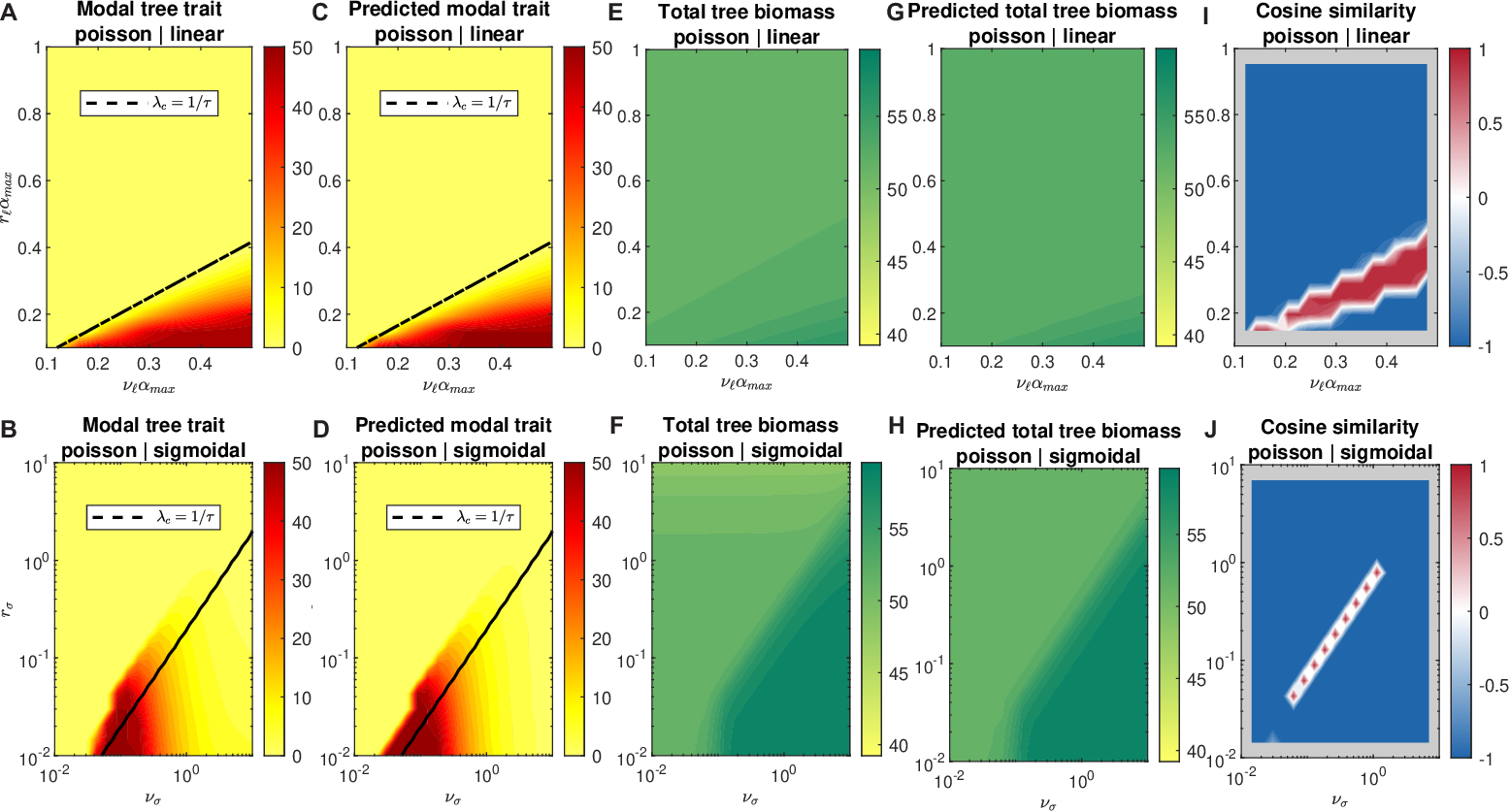}
        \caption{\textbf{Poisson fire regime. A,B:} Modal tree trait. \textbf{C,D:} Predicted modal tree trait. \textbf{E,F:} Total tree density. \textbf{G,H:} Predicted total tree biomass. \textbf{I,J:} Cosine similarity. For full figure captions, see \Cref{fig: periodic fires main,fig: cosine sim}.}
        \label{fig: poisson summary}
    \end{figure}
\end{document}